\documentclass[aps,prx,reprint,superscriptaddress,longbibliography,footinbib]{revtex4-2}

\usepackage[T1]{fontenc}
\usepackage[utf8]{inputenc}
\usepackage{amsmath,amssymb}
\usepackage{graphicx}
\usepackage{xcolor}
\usepackage{hyperref}
\hypersetup{hidelinks}
\graphicspath{{figures_MS/}}

\newcommand{\edR}[1]{\textcolor{red}{#1}}
\renewcommand{\edR}[1]{#1}

\newcommand{\UAME}{Departamento de F\'{i}sica de la Materia
                  Condensada, Universidad Aut\'{o}noma de Madrid,
                  E-28049 Madrid, Spain}
\newcommand{\IFIMAC}{Condensed Matter Physics Center (IFIMAC),
                     Universidad Aut\'{o}noma de Madrid, E-28049 Madrid, Spain}
\newcommand{\ICMM}{Instituto de Ciencia de Materiales de Madrid,
                   Consejo Superior de Investigaciones Cient\'{i}ficas,
                   E-28049, Madrid, Spain}
\newcommand{\UCM}{Departamento de Estructura de la Materia, F\'{i}sica
                  T\'{e}rmica y Electr\'{o}nica and Grupo Interdisciplinar de
                  Sistemas Complejos (GISC), Universidad Complutense de Madrid,
                  28040 Madrid, Spain}
\newcommand{\INC}{Instituto Nicol\'{a}s Cabrera (INC), Universidad Aut\'{o}noma
                  de Madrid, E-28049 Madrid, Spain}
\newcommand{\IFUNAM}{Instituto de F\'isica,
                     Universidad Nacional Aut\'onoma de M\'exico,
                     04510, Ciudad de M\'exico, M\'exico}
\newcommand{\UGrenoble} {Universit\'e Grenoble Alpes,
                        Grenoble 38000, France}
\newcommand{\CNRS} {CNRS, Institut N\'eel, Grenoble F-38042, France}

\begin{document}

\title{Graphene Flexure Drives Rotational Self-Alignment of Pb Nanoislands}

\author{Roberto Carrasco}
\altaffiliation{These authors contributed equally to this work.}
\affiliation{\UAME}

\author{Oscar Guti\'{e}rrez-Varela}
\altaffiliation{These authors contributed equally to this work.}
\affiliation{\ICMM}
\affiliation{\IFUNAM}

\author{Beatriz Vi\~{n}a-Baus\'{a}}
\affiliation{\UAME}

\author{Pierre Mallet}
\affiliation{\UGrenoble}
\affiliation{\CNRS}

\author{Jean-Yves Veuillen}
\affiliation{\UGrenoble}
\affiliation{\CNRS}

\author{Juan J. Mazo}
\affiliation{\UCM}

\author{Iv\'{a}n Brihuega}
\email{ivan.brihuega@uam.es}
\affiliation{\UAME}
\affiliation{\IFIMAC}
\affiliation{\INC}

\author{J. G. Vilhena}
\email{guilherme.vilhena@csic.es}
\affiliation{\ICMM}

\date{\today}


\begin{abstract}
The twist angle governs the properties of stacked materials, yet what selects it when an interface is free to equilibrate remains unresolved. For a rigid three-dimensional crystal on a two-dimensional sheet, in-plane elasticity offers no selection mechanism, and when the sheet is taken as the compliant partner it predicts a finite misalignment. Here we show that Pb(111) nanoislands on graphene instead lock to zero twist.
Using low-temperature scanning tunneling microscopy and lateral manipulation, we find that all islands lie within $1^{\circ}$ of the local graphene zigzag direction. The alignment is recovered after manipulation at 4.5~K, and islands pushed across a grain boundary rotate to match the zigzag direction of the new domain.
Molecular dynamics simulations trace this selection to picometer-scale out-of-plane moir\'e corrugations of the graphene. Suppressing this flexure flattens the rotational energy landscape, even though in-plane relaxation remains free. The aligning energy grows in proportion to the contact area, the interfacial gain is twice the elastic cost paid by the sheet, and misaligned islands relax through weakly damped sub-gigahertz oscillations. The realignment observed in experiment bounds the rotational friction within the range of structural superlubricity, at least 30 times below that of frictional metal--graphite contacts.
A continuum model condenses these results into a single scaling law: the aligning energy per unit area is proportional to $V_1'^{\,2}/(\kappa q^{4})$, where $V_1'$ is the interfacial corrugation strength, $\kappa$ the bending stiffness of the sheet, and $q$ the moir\'e wavevector. This is a flexural analogue of the Novaco--McTague mechanism, except that here the sheet, not the adsorbate, is the layer that relaxes. None of these ingredients is specific to Pb or graphene, so substrate flexure should be a general route to orientation selection for rigid crystals on two-dimensional materials.
\end{abstract}

\maketitle


\section{Introduction}
Twist engineering has emerged as a powerful means of tuning superconductivity~\cite{Cao2018,Park2025}, electronic structure~\cite{Carr2017,Ribeiro2018,Liye2026}, thermal transport~\cite{Jiang2023,Zhang2023,Wang2026}, and friction~\cite{Wang2024,Silva2024}.
However, translating this tunability into reliable control requires answering a fundamental question: when an interface is free to equilibrate, which twist angle does it select, and what forces govern that selection?
For incommensurate monolayers on rigid substrates, the Novaco--McTague (NM) planar elastic model provides a foundational framework. In this model, rotation allows the adsorbed layer to accommodate the substrate potential through soft in-plane transverse modes rather than stiffer longitudinal ones, generically stabilizing a finite misalignment~\cite{Novaco1977,McTague1979}. While this prediction holds for rare-gas monolayers on graphite~\cite{shaw_observation_1978} and remains central to orientational epitaxy~\cite{Manini2025}, van der Waals heterostructures break this picture: interfaces predicted to misalign often remain aligned~\cite{Guerra2017,Wang2018,Silva2020}, pointing to a relaxation channel that planar theory ignores.
Because bending an atomically thin crystal costs far less energy than stretching it, these lattices relax out of the plane, with an out-of-plane elasticity that the moir\'e itself modulates~\cite{Chiodini2026}. This flexure buckles freestanding moir\'e superlattices~\cite{WangTosatti2024} and drastically alters interfacial friction and contact mechanics~\cite{Ouyang2016,Andersson2020}.
In fully compliant bilayers, such out-of-plane relaxation completely erases the NM misalignment~\cite{Guerra2017,Silva2020}. Moir\'e corrugations of the sheet have likewise been linked to the preferred orientation of graphene on Ir(111)~\cite{Rogge2015} and on h-BN~\cite{Woods2016,Thurmer2017}.
In all these cases, however, the two-dimensional sheet is itself the object that rotates. Whether flexure of the substrate alone can orient a rigid, three-dimensional crystal remains an open question.

%

Metallic nanoislands on graphitic substrates provide a natural platform to address this question. They place a rigid, three-dimensional crystal on a compliant, atomically thin sheet across a weak, incommensurate van der Waals interface, and individual islands can be displaced with a scanning probe~\cite{Cherkez2018,CortesdelRio2023}. The same weak, incommensurate contact makes them canonical realizations of structural superlubricity~\cite{Hod2018,Muser2004}: their sliding friction is ultralow and scales sublinearly with the contact area~\cite{Dietzel2013,DeWijn2012,Wang2019}, even at ambient, contaminated interfaces~\cite{Cihan2016,Oo2024}.
Microscopically, the residual friction concentrates at the edges and corners of the contact rather than in its interior~\cite{Mandelli2018,Liao2022,Gao2025}, and the torque acting on elastically relaxed flakes has likewise been traced to their edges~\cite{Vijayan2026,Shao2026}.
Orientation and friction are coupled: rotation can drive a superlubric contact into a higher-friction locked orientation~\cite{Dienwiebel2004,Filippov2008,deWijn2011,Dietzel2018}, and even within the incommensurate regime, friction depends sensitively on the twist angle~\cite{Mandelli2015}.
So far, however, orientational dynamics have been resolved in driven contacts and colloidal analogues~\cite{Cao2022,Trillitzsch2018}, or as thermally activated rotation~\cite{WangD2016,Woods2016}, with the substrate treated as a passive potential. Preferred orientations of metallic islands on 2D materials are readily observed~\cite{Cherkez2018,CortesdelRio2023,Reidy2021,Reidy2022}, but whether the deformable substrate itself selects them, and how, has not been addressed.

Here, combining low-temperature scanning tunneling microscopy (STM) and lateral manipulation with all-atom molecular dynamics (MD) simulations and a continuum theory, we show that Pb(111) nanoislands on graphene select a robust zero-twist registry through substrate flexural back-action: the graphene, not the rigid island, accommodates the lattice mismatch, and it does so out of plane, a channel absent from planar epitaxy models.
A rigid island lacks the in-plane relaxation on which the NM construction relies; applied to this interface, the construction gives $21^{\circ}$ with Pb as the compliant partner and $12^{\circ}$ with graphene, never zero twist (\edR{Sec.~S7 of the Supplemental Material}~\footnote{See the Supplemental Material, appended after the references, for experimental details (Secs.~S1--S6), simulation details and additional analyses (Secs.~S7--S15), the continuum model (Sec.~S16), and Movies~S1--S6.}). By contrast, across 239 measurements on 42 islands, the island edges lie within $1^{\circ}$ of the local graphene zigzag direction.
This orientation is recovered after manipulation even at 4.5~K, where thermally activated reorientation is strongly suppressed, and islands moved across grain boundaries realign with the zigzag direction of the new domain, demonstrating that the angle is selected by the local interface rather than by growth history. Within a given domain, a tip strike at a vertex, a technique previously used to spin Sb islands on MoS$_2$~\cite{Nita2013}, rotates an island between symmetry-equivalent zigzag-locked orientations.
All-atom MD with selectively constrained degrees of freedom identifies graphene flexure as the channel that selects zero twist. The aligning energy grows in proportion to the contact area and follows the moir\'e wavevector as $q^{-4}$, as expected for a flexural analogue of orientational epitaxy in which the sheet, not the adsorbate, relaxes. A continuum model rationalizes this mechanism for a rigid crystal on a two-dimensional sheet, relating the aligning energy per unit area to moir\'e geometry, corrugation strength, and bending stiffness. Nonequilibrium simulations extend this framework to rotational relaxation, which proceeds through weakly damped sub-gigahertz oscillations, and the realignment itself bounds the rotational friction far below that of ordinary contacts.



\section{Results}
\subsection{Zero-Twist Alignment of Pb Nanoislands}

\begin{figure*}[tbp]
\centering
\includegraphics[width=0.80\textwidth]{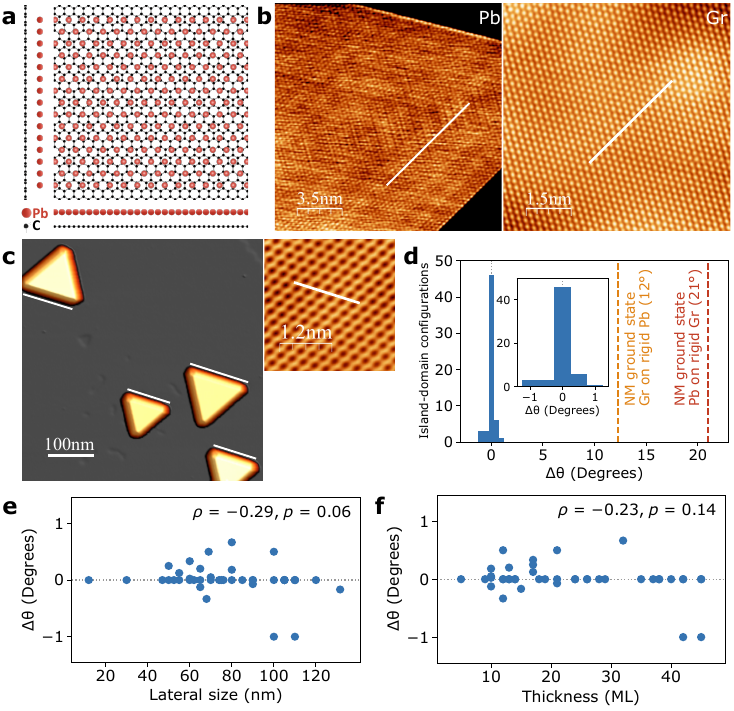}
\caption{
Pb nanoislands lock to the graphene zigzag direction.
(a) Ball model of a Pb(111) layer (red) on graphene (black) illustrating the incommensurate registry.
(b) Atomic-resolution STM images of a Pb island surface and of the underlying graphene (Pb: $I = 1.3$~nA, $V = 1.3$~mV, $17.3 \times 17.3$~nm$^2$; Gr: $I = 540$~pA, $V = 6$~mV, $7.6 \times 7.6$~nm$^2$), acquired consecutively over the same region under identical calibration. The white lines mark the close-packed Pb rows, parallel to the island edges, and the graphene zigzag direction, all mutually aligned.
(c) STM image (50~pA, 600~mV, $507 \times 507$~nm$^2$) of four triangular Pb islands grown on a single graphene domain, and atomic-resolution image of the graphene lattice underneath (500~pA, 6~mV, $2.9 \times 2.9$~nm$^2$). The white lines mark the local zigzag direction, parallel to the island edges.
(d) Twist angle $\Delta\theta$ between island edges and the local zigzag direction for 59 island--domain configurations (42 islands, 38 domains, 239 measurements, bin width $0.5^{\circ}$, inset: central region). Dashed lines: NM ground states at $21^{\circ}$ and $12^{\circ}$ (\edR{Sec.~S7}).
(e),(f) Twist angle versus island lateral size (e) and thickness (f), one point per island, averaged over the domains on which it was measured. Neither correlation is statistically significant. Spearman rank coefficients $\rho$ and $p$-values are given in each panel.
}
\label{fig:align}
\end{figure*}

We grew multi-domain epitaxial graphene on $\text{SiC}(000\bar{1})$ and deposited Pb at room temperature (Methods, \edR{Secs.~S1--S3}).
Pb forms randomly distributed nanoislands with predominantly hexagonal and triangular morphologies and their (111) planes parallel to the interface (\edR{Sec.~S3, Figs.~S1 and S2})~\cite{Cherkez2018,CortesdelRio2021,CortesdelRio2023}. Atomic-resolution STM imaging shows that the Pb atomic rows run parallel to the island edges (\edR{Fig.~S1}), so each island's crystallographic orientation can be read directly from its contour.
Imaging of the underlying graphene shows that the island edges run parallel to the local zigzag direction in every domain examined (\edR{Fig.~\ref{fig:align}}).
This holds across the entire data set. Measurements on 42 islands over 38 crystallographically distinct domains in nine samples (239 measurements in total) yield a single distribution centered at zero twist, with a mean of $0.0^{\circ} \pm 0.4^{\circ}$, where the uncertainty is the repeatability of the measurement. All 59 island--domain configurations lie within $1^{\circ}$ of the zigzag direction (\edR{Fig.~\ref{fig:align}(d), Sec.~S5}). The alignment shows no significant correlation with island lateral size (12--132~nm) or thickness (5--45~ML) (Spearman $p \geq 0.06$; \edR{Fig.~\ref{fig:align}(e,f)}).
No configuration approaches the NM ground state, which lies at $21^{\circ}$ from zigzag, or at $12^{\circ}$ if graphene rather than Pb is assigned the compliant role (\edR{Sec.~S7}).

\begin{figure*}[tbp]
\centering
\includegraphics[width=0.75\textwidth]{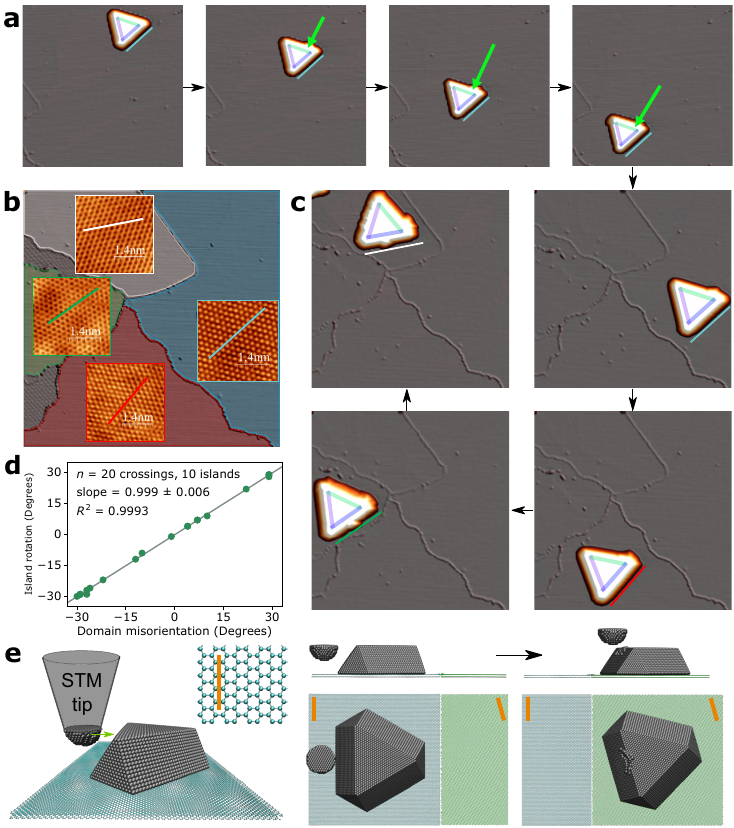}
\caption{
Manipulated Pb nanoislands keep their orientation within a domain and realign with the local zigzag direction upon crossing a grain boundary.
(a) Consecutive STM images (50~pA, 600~mV, $260 \times 260$~nm$^2$) of a single island pushed repeatedly within one domain (blue domain in (b)). Green arrows mark the tip contact point and the imposed displacement. Cyan lines mark the same edge throughout: the island keeps its orientation from one image to the next.
(b) STM image (50~pA, 600~mV, $210 \times 210$~nm$^2$) of the graphene substrate with four differently oriented domains, colored for clarity. Atomic-resolution insets (1.2~nA, 150~mV, $3.6 \times 3.6$~nm$^2$) resolve each lattice, with colored lines marking the zigzag direction.
(c) STM images (50~pA, 600~mV, $210 \times 210$~nm$^2$) of the same island after successive manipulations onto each domain, continuing the sequence in (a). Arrows give the chronological order. The colored triangle is a fixed reference frame overlaid on the island. In every domain, the island edges lie along the local zigzag direction (colored lines).
(d) Island rotation versus domain misorientation for 20 crossings on 10 islands, with linear fit slope $0.999 \pm 0.006$, $R^2 = 0.9993$. The gray line is the identity.
(e) Schematic of the manipulation protocol: side views of the tip pushing the island across a domain boundary, and top views before and after a push, with orange lines marking the zigzag direction as defined in the inset.
}
\label{fig:manip}
\end{figure*}

Lateral manipulation of individual islands with the STM tip~\cite{CortesdelRio2023} provides an independent test (\edR{Fig.~\ref{fig:manip}, Sec.~S4}). Pushed within a single graphene domain, an island translates over hundreds of nanometers with no detectable net rotation between consecutive images, retaining its registry with the lattice (\edR{Fig.~\ref{fig:manip}(a), Figs.~S3 and S5}), which shows that the tip itself does not set the orientation.
When the same island is pushed across a grain boundary into a domain of different orientation (\edR{Fig.~\ref{fig:manip}(b)}), it rotates, and its edges end up along the zigzag direction of the new domain (\edR{Fig.~\ref{fig:manip}(c), Movie~S1}). The reorientation is reversible and repeatable (\edR{Sec.~S4, Fig.~S4}).
Ten islands were transferred across 20 crossings spanning domain misorientations from $-30^{\circ}$ to $+29^{\circ}$, and the island rotation follows the change in domain orientation with a slope of $0.999 \pm 0.006$ and $R^2 = 0.9993$ (\edR{Fig.~\ref{fig:manip}(d)}). Because both angles are defined modulo $60^{\circ}$, this slope restates that the island is aligned on both sides of every crossing; what it adds is that the orientation changes at each crossing, so it is set by the local substrate lattice, independently of island dimensions (\edR{Fig.~\ref{fig:align}(e,f)}) and growth history.
The alignment is re-established after each manipulation at 4.5~K, where $k_{\rm B}T = 0.39$~meV. Thermal activation cannot account for this reorientation, and the island is already realigned in the first image acquired after the tip is retracted (\edR{Sec.~S4}), unlike the thermally driven rotation of graphene on h-BN~\cite{WangD2016,Woods2016} or that anticipated for MoS$_2$ on graphene~\cite{Silva2020}. The alignment also persists at 77~K (\edR{Sec.~S6, Fig.~S7}) and in the presence of point defects, visible as dark features within the domains in \edR{Fig.~\ref{fig:manip}(c)}.

\subsection{Flexural Origin of the Alignment}
\label{sec:flexure}
\begin{figure*}[tbp]
\centering
\includegraphics[width=\textwidth]{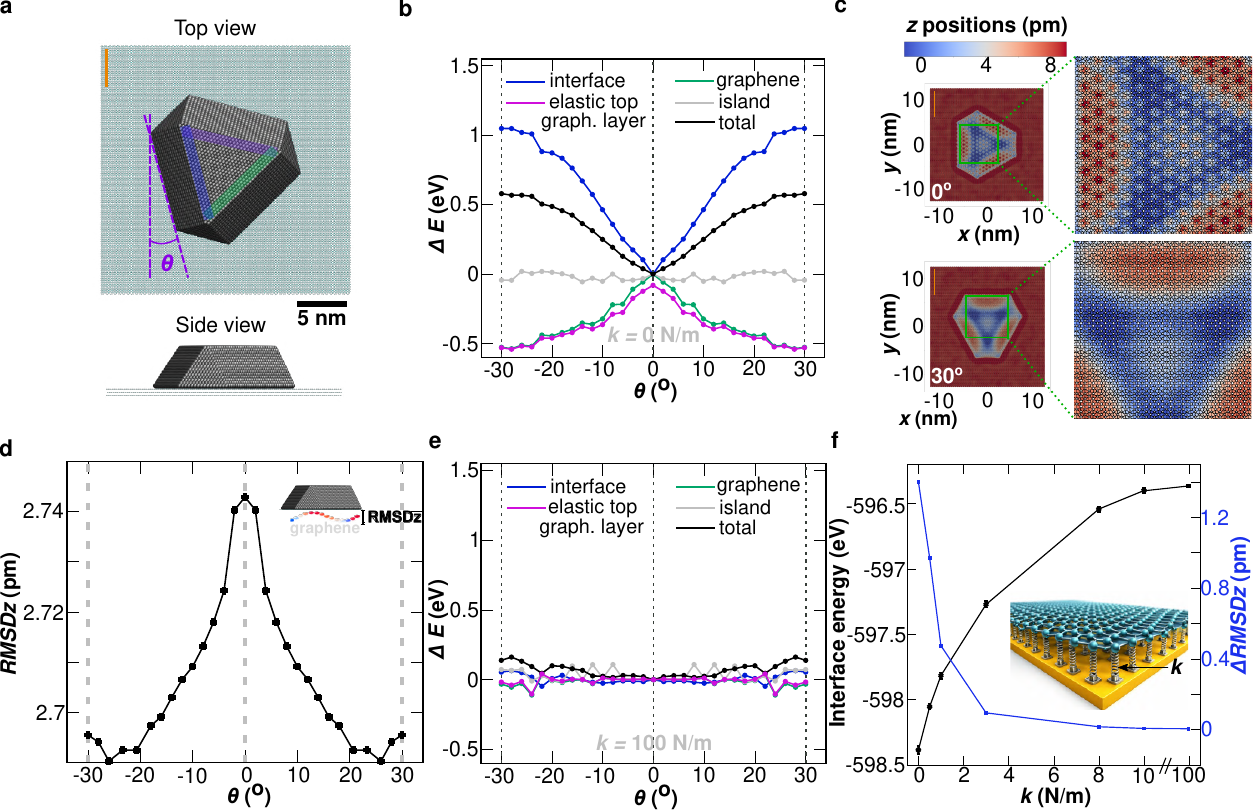}
\caption{
Graphene flexure locks the Pb island at zero twist.
(a) Atomic representation of the simulated system: three graphene layers with a lateral size of $\sim$25~nm and a truncated-octahedral Pb(111) nanoisland fifteen atomic layers ($\sim$4~nm) high, with long edges of 10~nm. The orange bar marks the graphene zigzag direction, and $\theta$ is the angle between an island edge and this direction.
(b) Angular dependence of the energy components for unconstrained graphene ($k = 0$~N/m): island--graphene interface, full graphene substrate, intralayer elastic energy of the top graphene sheet, internal energy of the Pb island, and their total, corrected for the kinetic-energy excess of each run (Methods). Energies are referenced to $\theta = 0^{\circ}$, the zigzag-aligned equilibrium, and $\pm 30^{\circ}$ corresponds to the armchair orientation. Data for $\theta < 0$ are obtained by symmetry.
(c) Maps of the out-of-plane positions of the top-layer carbon atoms at $0^{\circ}$ and $30^{\circ}$. Right panels show magnified views of the green boxed regions. The orange bar marks the zigzag direction, as in (a).
(d) Root-mean-square out-of-plane displacement (RMSD$_z$) of the top graphene layer versus $\theta$ (inset: definition), peaking at the aligned orientation. Its variation is small ($\sim$1.5\%) because RMSD$_z$ is dominated by the long-wavelength deformation common to all angles, whereas the moir\'e-periodic component visible in (c) carries the angular dependence.
(e) Same energy decomposition as in (b) under a stiff harmonic constraint ($k = 100$~N/m) on the $z$ position of every carbon atom: the angular dependence vanishes to within $\sim$0.15~eV.
(f) Interfacial energy (left axis) and corrugation change $\Delta\mathrm{RMSD}_z(k) = \mathrm{RMSD}_z(k) - \mathrm{RMSD}_z(100~\mathrm{N/m})$ (right axis) versus constraint stiffness $k$, for the island at $\theta = 0^{\circ}$. The horizontal axis is broken between 10 and 100~N/m. Inset: sketch of the harmonic $z$ constraint.
}
\label{fig:mech}
\end{figure*}

To identify the mechanism behind this alignment, we performed MD simulations of truncated-octahedral Pb nanoislands of several sizes deposited on trilayer graphene (\edR{Fig.~\ref{fig:mech}(a)}, Methods, and \edR{Sec.~S8, Fig.~S8}).
Unless stated otherwise, results correspond to the island with 10~nm long edges.
We first analyzed the energetic contributions as a function of the island orientation angle $\theta$, measured from the graphene zigzag direction (\edR{Fig.~\ref{fig:mech}(b)}).
The total potential energy, comprising the internal energies of the graphene substrate and of the Pb island and their mutual interaction, exhibits a well-defined global minimum at $0^{\circ}$, consistent with the STM observations (\edR{Figs.~\ref{fig:align} and \ref{fig:manip}}). By contrast, the NM construction (\edR{Sec.~S7}), which assumes an adsorbate relaxing in plane, predicts an equilibrium angle of $\theta \simeq 21^{\circ}$, which falls in a high-energy region of the simulated rotational profile.
 The internal energy of the Pb island barely varies with angle (gray line in \edR{Fig.~\ref{fig:mech}(b)}). The island therefore undergoes negligible in-plane deformation and behaves as a rigid body, so the adsorbate relaxation on which NM relies is negligible.
Only for the largest island studied does the Pb internal energy develop a weak preference for $0^{\circ}$, with an angular variation of about $10\%$ of the corresponding interfacial-energy variation (\edR{Sec.~S10, Fig.~S9}).

The variation in the interfacial energy ($\sim 1$~eV) is nearly twice that of the total energy ($\sim 0.6$~eV), pointing to a competing contribution of opposite sign from the substrate.
Isolating the substrate energy, which includes both intra- and interlayer interactions, reveals a trend opposite to that of the interface: the graphene energy reaches its global maximum at the $0^{\circ}$ equilibrium orientation and decreases with angle (green line in \edR{Fig.~\ref{fig:mech}(b)}).
At equilibrium, the graphene therefore sits in its highest-energy configuration, paying an elastic cost that the interfacial gain more than repays.
This trade-off explains why the NM angle is not observed. NM misalignment requires a compliant monolayer relaxing in-plane on a rigid substrate~\cite{Novaco1977,Guerra2017}. Here, the adsorbate stays rigid and the substrate yields, and it does so out of the plane, through a channel absent from the NM energy functional.
A layer-by-layer decomposition shows that this stored energy is dominated by the intralayer elastic energy of the topmost graphene sheet, in direct contact with the island, whose angular dependence closely follows that of the full substrate (pink and green lines in \edR{Fig.~\ref{fig:mech}(b)}). The elastic cost of alignment is thus carried by the contact layer itself, not by the layers beneath.
The factor of two between the interfacial gain and the elastic cost is the signature of linear elastic relaxation in a periodic potential: for a deformation $w$ driven by a coupling $V_1' w$ against the bending stiffness $\kappa q^{4}$ of Eq.~(\ref{eq:flex}), minimizing gives an interfacial gain $-\tfrac{3}{2}V_1'^{\,2}/\kappa q^{4}$, twice the elastic cost $\tfrac{3}{4}V_1'^{\,2}/\kappa q^{4}$ (\edR{Sec.~S16}).

The carbon atoms in contact with the island undergo coordinated out-of-plane displacements that form a moir\'e corrugation pattern, set by the lattice mismatch between the two incommensurate structures~\cite{Guerra2017}. This deformation depends strongly on $\theta$ (\edR{Fig.~\ref{fig:mech}(c), Sec.~S12, Fig.~S12}).
At $0^{\circ}$ the graphene follows the moir\'e, developing a corrugation with a lattice constant of $\sim$8.5~\AA{} (\edR{Fig.~\ref{fig:mech}(c)}, top), given by $4\pi/(\sqrt{3}\,|G_{\rm Gr} - G_{\rm Pb}|)$ with $|G_{\rm Gr} - G_{\rm Pb}| \approx$ 0.85~\AA$^{-1}$ for the relaxed lattices of the contact (Pb contact layer, 3.45~\AA).
Because graphene bends far more easily than it stretches, a picometer-amplitude modulation at this wavelength costs little elastic energy, and the sheet can afford to follow it~\cite{Silva2020}.

Upon misalignment the moir\'e contracts. Fourier analysis of the simulated corrugation gives periods of 8.51, 7.60, and 5.97~\AA{} at $0^{\circ}$, $10^{\circ}$, and $20^{\circ}$, matching the moir\'e periods of the relaxed lattices (8.53, 7.60, and 5.98~\AA); at $30^{\circ}$ the moir\'e harmonic (4.70~\AA) is weaker than the long-wavelength background.
Since the bending cost grows as the fourth power of the wavevector (\edR{Sec.~S16}), reproducing the moir\'e becomes rapidly more expensive as $\theta$ increases, roughly tenfold between $0^{\circ}$ and $30^{\circ}$, and the moir\'e-periodic component of the corrugation is progressively suppressed.
At $30^{\circ}$ this component is barely visible in the out-of-plane displacement, which retains mainly a smooth, long-wavelength modulation (\edR{Fig.~\ref{fig:mech}(c)}, bottom), and the elastic energy stored in the sheet is released along the way (\edR{Fig.~\ref{fig:mech}(b)}).
The total corrugation follows the same trend: RMSD$_z$ is maximal at $0^{\circ}$ and decreases with misorientation (\edR{Fig.~\ref{fig:mech}(d)}), although by only $\sim$1.5\%, because it is dominated by the long-wavelength component common to all angles.
Remarkably, these vertical displacements amount to only a few picometers, and the moir\'e-periodic component that carries the angular dependence is smaller still, about 1~pm at $0^{\circ}$ and at most $\sim$0.1~pm at $30^{\circ}$ (\edR{Sec.~S16}), so picometer-scale distortions suffice to reshape the interfacial energetics.

To test the causal role of out-of-plane relaxation directly, we performed control simulations in which the vertical motion of all carbon atoms was suppressed by a stiff harmonic constraint ($k = 100$~N/m) along $z$.
With vertical motion suppressed, the orientation dependence of every energy contribution vanishes, leaving a flat energy landscape with residual variations below $\sim$0.15~eV (\edR{Fig.~\ref{fig:mech}(e)}). The suppression of corrugation that restores the NM minimum for h-BN or MoS$_2$ on graphene~\cite{Guerra2017,Silva2020} fails to do so here, because the in-plane relaxation channel of a rigid three-dimensional island remains inert.
Varying the constraint stiffness $k$ systematically confirms the direct coupling between out-of-plane relaxation and interfacial stabilization. As vertical motion is progressively constrained, the interfacial energy increases monotonically and saturates above $k \approx 10$~N/m (\edR{Fig.~\ref{fig:mech}(f)}), because it is dominated by the long-wavelength deformation of the sheet under the island, which a weak restraint already suppresses; the moir\'e corrugation that selects the angle is stiffer and is switched off only at larger $k$ (\edR{Sec.~\ref{sec:model}}).
Taken together, these control simulations identify the flexural response of graphene as the channel that selects zero twist.

The depth of the aligning well grows in proportion to the contact area. At $30^{\circ}$, the interfacial well is $\approx$1.05, 1.76, and 2.58~eV for islands with contact areas of 156, 264, and 396~nm$^2$, a nearly constant 6.5--6.7~meV/nm$^2$ (\edR{Sec.~S10, Fig.~S9}); a fit gives a well $\propto A^{0.97 \pm 0.01}$, whereas the contact perimeter grows only by factors of 1.33 and 1.65. The aligning energy is therefore an interfacial energy density, set throughout the contact rather than at its boundary.

The mechanism is also robust to the stacking variations present in multilayer graphene. When the top two graphene layers are rotated relative to each other by an angle $\theta_G$, they generate a graphene--graphene moir\'e pattern whose period $P = a/[2\sin(\theta_G/2)]$ and orientation $\alpha = \pi/6 - \theta_G/2$, measured from the zigzag direction of the top layer, both depend on $\theta_G$, with $a$ the graphene lattice parameter~\cite{varchon_rotational_2008,Brihuega2012}. In each of the five twisted domains examined, the islands remain locked to the zigzag direction of the top graphene layer, irrespective of the period or orientation of the underlying moir\'e (\edR{Sec.~S11, Fig.~S11(a)}). Simulations with a finite interlayer twist ($\theta_G \simeq 10^{\circ}$) preserve the $0^{\circ}$ minimum, with a well comparable to or deeper than that of the untwisted case ($\sim$1.5 versus $\sim$1.0~eV in interfacial energy, a difference that rests mainly on the $30^{\circ}$ point; \edR{Sec.~S11, Fig.~S11(b)--(d)}).

\begin{figure*}[tbp]
\centering
\includegraphics[width=\textwidth]{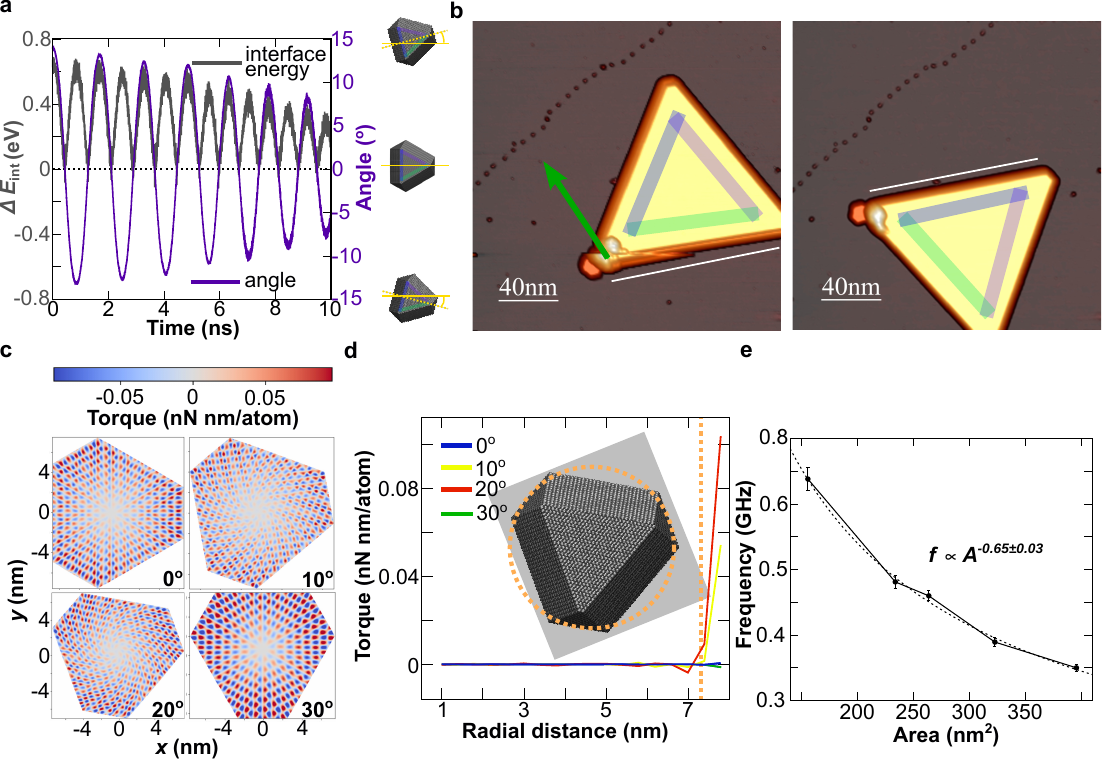}
\caption{
 Rotational relaxation and torque distribution of misaligned islands.
(a) Interfacial energy (gray, left axis) and orientation angle (purple, right axis) versus time for an island released at $14^{\circ}$ from the zigzag direction. The island executes a damped oscillation that decays toward $0^{\circ}$ (\edR{Movie~S2}). The side panels depict the island oscillating about the aligned orientation.
(b) STM images (50~pA, 600~mV, $200 \times 200$~nm$^2$) of a Pb island before (left) and after (right) a tip strike at one of its vertices, marked by the green arrow. The island rotates by $60^{\circ}$, the smallest rotation restoring an equivalent registry with the graphene lattice, and realigns with the local zigzag direction (white lines) despite an adsorbate at one vertex and nearby substrate defects. The colored triangle is a fixed reference frame, as in \edR{Fig.~\ref{fig:manip}(c)}.
(c) Maps of the tangential torque per atom in the interfacial Pb layer for four island orientations (\edR{Sec.~S13, Figs.~S13 and S14}). At the high-symmetry angles ($0^{\circ}$, $30^{\circ}$), the distribution is balanced, whereas at $10^{\circ}$ and $20^{\circ}$ it is chirally asymmetric.
(d) Tangential torque per atom versus radial distance from the island center of mass (\edR{Sec.~S14, Fig.~S15}). The orange dashed line marks the radius of the orange circle on the island sketch. The torque per atom is largest at the contact boundary, most strongly in the outermost shells, which contain the vertices. The net torque, a residual hundreds of times smaller than the per-atom values, is not resolved on this scale (\edR{Sec.~S14}). 
(e) Oscillation frequency $f$ versus interfacial contact area $A$ for five island sizes of equal height. Points are means over five trajectories per size (four for the 17.5~nm island), and error bars are standard deviations (\edR{Sec.~S15, Fig.~S16}). The frequency falls as $f \propto A^{n}$, with $n = -0.65 \pm 0.03$.
}
\label{fig:torque}
\end{figure*}

\subsection{ Rotational Relaxation and Torque Distribution}
We next followed the rotational dynamics directly. The Pb nanoisland was initialized at a misalignment of $14^{\circ}$ and allowed to rotate freely while translational drift was suppressed (\edR{Sec.~S9}).
Both the orientation angle and the interfacial energy exhibit a well-defined damped oscillation (\edR{Fig.~\ref{fig:torque}(a), Movie~S2}), the energy oscillating at twice the angular frequency, as expected for a harmonic well, and the dissipative relaxation drives the island toward the global equilibrium at $0^{\circ}$. At this amplitude the well is already strongly anharmonic, with the energy at about 60\% of its depth, so the frequencies reported below characterize the relaxation at fixed amplitude rather than the small-amplitude stiffness.
Experimental evidence of the rotational mobility is obtained by using the STM tip to rotate individual nanoislands within the same graphene domain.
In one clear example, a localized tip impact at a vertex of a large island ($\approx$120~nm) induced a discrete $60^{\circ}$ rotation between two symmetry-equivalent zigzag-locked orientations, as captured by the before-and-after STM images in \edR{Fig.~\ref{fig:torque}(b)} (see also \edR{Sec.~S4}).
This shows that the alignment is restored on a fixed substrate after an imposed rotation, not only upon domain-boundary crossings, and that it can be externally unlocked.

The tangential torque distribution within the Pb layer in contact with graphene shows how this rotation is driven at the atomic scale (\edR{Fig.~\ref{fig:torque}(c), Secs.~S13 and S14} ).
At the high-symmetry orientations, $\theta = 0^{\circ}$ and $30^{\circ}$, the tangential torque per atom is symmetrically distributed and cancels, so both are equilibria, stable at $0^{\circ}$ and unstable at $30^{\circ}$.
At intermediate angles, the symmetry is broken, and the distribution acquires a clear chiral asymmetry with a net torque toward $0^{\circ}$ (\edR{Fig.~\ref{fig:torque}(c)}, $10^{\circ}$ and $20^{\circ}$). Maps at finer angular steps show this chirality emerging as the island leaves $0^{\circ}$ and vanishing again as it approaches $30^{\circ}$ (\edR{Figs.~S13 and S14}).
The radial decomposition (\edR{Fig.~\ref{fig:torque}(d), Sec.~S14}) shows that the torque per atom is largest at the contact boundary, most strongly in the outermost shells, which contain the vertices, echoing the edge and corner pinning that governs sliding friction in superlubric contacts~\cite{Mandelli2018,Liao2022,Gao2025} and the boundary-dominated torque of twisted flakes under external torsion~\cite{Vijayan2026,Shao2026}.
 The per-atom values, however, are of order $10^{-2}$~nN\,nm, whereas the net torque, given by the slope of the total energy in \edR{Fig.~\ref{fig:mech}(b)}, about 1~eV/rad on average between $0^{\circ}$ and $30^{\circ}$, amounts to only $\sim$$10^{-4}$~nN\,nm per contact atom (\edR{Sec.~S14}). The net torque is thus a small residual of large, mostly compensating local contributions, and the maps alone cannot locate it; the area scaling of the well (\edR{Sec.~\ref{sec:flexure}}) shows that it is set by the whole contact. An energy proportional to the area is equivalent to a net torque transmitted through the contact boundary, where the local compensation is incomplete (\edR{Sec.~S16}).

The size dependence of the rotational dynamics provides a further test (\edR{Fig.~\ref{fig:torque}(e), Sec.~S15, Fig.~S16, Movies~S2--S6}).
For five island sizes of equal height, fitting the trajectories to a damped harmonic oscillator yields frequencies between 0.35 and 0.64~GHz that fall with the contact area $A$ as $f \propto A^{n}$, with $n = -0.65 \pm 0.03$.
For a rigid island, $f = (2\pi)^{-1}\sqrt{K/I}$, where $K = -dT/d\theta$ is the angular stiffness, $T$ the restoring torque, and $I$ the moment of inertia. The five simulated islands have the same height but are not geometrically similar, and their moment of inertia, computed from the atomic coordinates, grows as $I \propto A^{2.28 \pm 0.02}$ (\edR{Sec.~S15}).
 An aligning energy proportional to the contact area then gives $K \propto A$ and $f \propto A^{-0.64}$, whereas an energy localized at the boundary, along the contour or at the vertices, gives $K \propto A^{1/2}$ and $f \propto A^{-0.89}$ (\edR{Sec.~S15}).
The measured exponent agrees with the first and is far from the second: the angular stiffness $K = (2\pi f)^{2} I$ is proportional to the contact area for all five islands. The dynamics thus confirm, independently of the static well depths of \edR{Sec.~\ref{sec:flexure}}, that the aligning energy is set by the whole contact.

The oscillations are weakly damped: the amplitude falls by only 10--35\% over the 10~ns trajectories, which span several oscillation periods (\edR{Sec.~S15}). Damping in our simulations depends on the thermostatted bottom layer and the finite periodic cell, and omits electronic friction. The experiment gives an independent bound. An island pushed across a grain boundary is found within $1^{\circ}$ of the new zigzag direction (at $0^{\circ}$ in 16 of 20 crossings), so static friction cannot hold it short of alignment; for a contact of effective radius $R$ this requires a mean friction stress $\tau_f \lesssim \frac{3}{2}\varepsilon''(0)\,\theta_{\rm res}/R$, with $\varepsilon''(0)$ the curvature of the aligning energy per unit area. The bound is stricter for larger islands. For the largest transferred island (131.5~nm), $\tau_f \lesssim 15$--30~kPa, depending on whether $\theta_{\rm res}$, the largest misalignment compatible with the measurement, is taken as half the $1^{\circ}$ reading step or the full step (\edR{Sec.~S15, Table~S3}). This lies within the range of structural superlubricity~\cite{Dietzel2013}, 35 to 70 times below the shear stress of frictional metal nanoparticles on graphite~\cite{Dietzel2008} and 80 to 170 times below that of commensurate van der Waals contacts under twist~\cite{Shao2026}. By contrast, MoS$_2$ flakes on graphite, with a comparable aligning energy ($\approx$9~meV/nm$^2$ between $0^{\circ}$ and $30^{\circ}$), reorient only after annealing at 450~$^{\circ}$C and stop near $1.5^{\circ}$~\cite{Liao2023}. The bound concerns static friction, the torque that could hold an island short of alignment, while the weak damping of the simulated oscillations points the same way for the dynamics. Together they place the rotation of these islands in the superlubric regime: rotational friction far below that of ordinary contacts, the rotational counterpart of structural superlubricity~\cite{Dietzel2013,Wang2019}. How it scales with contact area remains to be established.

\subsection{A Minimal Model of Flexure-Driven Alignment}
\label{sec:model}
To identify the parameters that govern this self-alignment and extend our findings to other physisorbed rigid adsorbates on 2D sheets, we developed a minimal continuum model (\edR{Sec.~S16}).
We treat graphene as a thin elastic plate subjected to the moir\'e-modulated normal pressure of the island. Each moir\'e harmonic of wavevector $\mathbf{q}_m$ drives a corrugation of amplitude  $w_q = V_1'/(\kappa q^{4})$, which costs bending energy and lowers the interfacial energy. To second order in the corrugation strength, the interfacial gain is twice the elastic cost, as in \edR{Fig.~\ref{fig:mech}(b)}, and the net energy per unit contact area is
\begin{equation}
\frac{E_{\rm flex}}{A} \;\simeq\; -\frac{3}{4}\,\frac{V_1'^{\,2}}{\kappa\, q^{4}},
\label{eq:flex}
\end{equation}
where $V_1'$ is the normal derivative, at the equilibrium separation, of the moir\'e-periodic part of the island--graphene interaction, $\kappa$ is the bending stiffness of the sheet, $q$ is the moir\'e wavevector, and the factor 3 counts the three symmetry-equivalent harmonics.
This is a flexural analogue of the NM mechanism: there the adsorbate relaxes in plane against its in-plane elastic stiffness; here the sheet relaxes out of plane against the bending stiffness $\kappa q^{4}$.
The aligning energy vanishes for a rigid substrate ($\kappa \rightarrow \infty$), as in the constrained simulations of \edR{Fig.~\ref{fig:mech}(e)}, and is largest for a long moir\'e (small $q$), because a short-wavelength corrugation costs more bending energy and is therefore shallower.
Misalignment contracts the moir\'e and weakens the energy gain as $q^{-4}$, by nearly an order of magnitude between $0^{\circ}$ and $30^{\circ}$.
Using only $q(\theta)$ from the lattice constants, Eq.~(\ref{eq:flex}) predicts $\Delta E(10^{\circ})/\Delta E(30^{\circ}) \approx 0.41$ and $\Delta E(20^{\circ})/\Delta E(30^{\circ}) \approx 0.84$, against 0.44 and 0.83 for System~1, 0.43 and 0.85 for System~2, and 0.41 and 0.83 for System~3 (\edR{Sec.~S10, Fig.~S9}).
Because Eq.~(\ref{eq:flex}) is an energy density, the aligning energy and the restoring torque grow with the contact area, as the simulations show (\edR{Sec.~\ref{sec:flexure}}).
The laterally uniform adhesion $V_0$ does not enter Eq.~(\ref{eq:flex}): its curvature only slightly stiffens the response (\edR{Sec.~S16}), and its other contribution comes through the incomplete moir\'e periods at the contact boundary, which shape the local torque distribution of \edR{Fig.~\ref{fig:torque}(c,d)} but not the area-proportional energy.
At $30^{\circ}$ the second reciprocal star of Pb pairs with that of graphene and would produce a longer moir\'e, of $\approx$11.3~\AA, but the simulations show that this harmonic is not excited: the corrugation at $30^{\circ}$ has the first-star period of 4.6~\AA{}, and the continuum model puts its contribution to the well at about 1\% (\edR{Sec.~S16}).
Finally, the harmonic restraint of \edR{Fig.~\ref{fig:mech}(f)} enters the plate equation in parallel with the bending term, replacing $\kappa q^{4}$ by $\kappa q^{4} + k/A_{\rm at}$, with $A_{\rm at}$ the area per carbon atom.
 This sets the scale $k \simeq \kappa q^{4} A_{\rm at} \simeq$ 31~N/m  above which the moir\'e corrugation, and with it the angular selection, is switched off. The interfacial energy at $\theta = 0^{\circ}$ saturates earlier, near 10~N/m, because it is dominated by the long-wavelength deformation, and the same expression reproduces the monotonic suppression of the corrugation with $k$ (\edR{Fig.~\ref{fig:mech}(f)}). 

\section{Conclusions}
Controlling the twist angle between two crystals is a powerful route to engineering the properties of their interface.
Yet for a rigid crystal resting on a two-dimensional sheet, it remains unclear what selects this angle and how the crystal reaches it.
Combining experiment, atomistic simulation, and continuum theory, we show that Pb(111) nanoislands on graphene rotate into a zero-twist orientation that in-plane elasticity does not select.
They recover this alignment after every manipulation at 4.5~K, a temperature at which thermal activation is strongly suppressed, whether pushed onto a domain of different orientation or, in one clear example, struck at a vertex.
This process is governed by a single channel.
Because graphene bends far more easily than it stretches, it absorbs the lattice mismatch through picometer-scale out-of-plane corrugations. Suppressing this flexural channel erases angular selection entirely.
The aligning energy is set across the whole contact: it grows in proportion to the contact area and scales as $E_{\rm flex}/A \propto V_1'^{\,2}/(\kappa q^{4})$. The corrugation strength $V_1'$ is set by the interface chemistry, the bending stiffness $\kappa$ is an intrinsic property of the sheet, and the moir\'e wavevector $q$ is fixed by the lattice mismatch and the twist.
None of these quantities is specific to Pb or to graphene, so the same rule is expected to hold for rigid crystals physisorbed on two-dimensional sheets: the selected orientation is the one that maximizes $\sum_m |V_1'(q_m)|^{2}/(\kappa q_m^{4})$, which need not be zero twist for other lattice ratios. A softer sheet or a longer moir\'e tightens the orientational lock, and a stiffer sheet or a shorter moir\'e releases it.
The orientation of a crystal on a compliant sheet can thus be designed through the adsorbate, the sheet, and their mismatch.
Once released, a misaligned island does not creep toward alignment. In our simulations it rings as a weakly damped sub-gigahertz oscillator, and in the experiment its rotational friction is bounded within the range of structural superlubricity, at least 30 times below that of frictional metal--graphite contacts.
Wherever a stiff crystal rests on a bendable lattice, as in most 2D materials, the substrate is not a passive stage but the active agent selecting the twist, turning interfacial orientation from a processing variable into a material property.

\section{Methods}
\label{sec:methods}

\subsection{Sample Preparation}
Multilayer graphene was grown by thermal decomposition of the carbon face of 6H-SiC$(000\bar{1})$. After etching in an Ar/H$_2$ mixture, the substrate was annealed at $\sim$1600~$^\circ$C under $\sim$1~bar of Ar for about 30~min in a radio-frequency furnace~\cite{KUMAR2016,Huder2016}. The resulting films consist of rotationally disordered layers with single-crystal domains 100--500~nm wide, whose topmost layers behave as nearly neutral, electronically decoupled monolayer graphene~\cite{varchon_rotational_2008,mallet_role_2012}. Pb was evaporated onto the graphene at room temperature in ultrahigh vacuum (UHV) at 0.5--2.0~ML/min, monitored with a quartz microbalance, to a total coverage of $\approx$2~ML. Pb grows in Volmer--Weber mode, forming truncated-octahedral fcc(111) islands 1.4--13~nm high and 10--200~nm wide, with no wetting layer~\cite{Cherkez2018}. Graphene growth, Pb deposition, imaging, and manipulation were performed within the same UHV system.

\subsection{STM Imaging and Manipulation}
Measurements were performed with a home-built low-temperature STM at $T_{\rm sample} \approx 4.5$~K ($T_{\rm tip} \approx 3.0$~K)~\cite{Ugeda2010}, and at 77~K for the experiments of \edR{Sec.~S6}, in constant-current mode with W, PtIr, and Pb-terminated tips. Images were processed with WSxM~\cite{horcas_span_2007}. Island and graphene orientations were determined from images acquired consecutively under identical calibration. Island edges were fitted manually, and the graphene zigzag direction was obtained by line fitting and fast Fourier transform. Islands were manipulated by placing the tip at tunneling distance over graphene (50~pA, 600~mV), opening the feedback loop, setting the bias to $\sim$0~mV, and moving the tip laterally at $\sim$100~nm/s into the island edge, which was then pushed ahead of the tip by mechanical contact (\edR{Sec.~S4}). Rotations within a domain were induced by a localized tip impact at an island vertex, with the same parameters (\edR{Sec.~S4}). Of 284 measurements, 45 were excluded because of adsorbates, contact with a large defect or with another island, an island caught at a grain boundary, or an uncertain domain orientation (\edR{Sec.~S5}). The graphene lattice orientation was measured on unfiltered images whenever the atomic lattice was resolved, and otherwise after a Fourier filter that keeps only the lattice peaks.

\subsection{Molecular Dynamics Simulations}
Simulations were performed with LAMMPS~\cite{LAMMPS2022}. The substrate consisted of three AB-stacked graphene layers ($25 \times 25$~nm$^2$ for the reference system) with periodic boundary conditions in $x$ and $y$. Truncated-octahedral Pb(111) islands, fifteen atomic layers high and with long edges of 10~nm for the reference system, were built with ASE~\cite{ASE2017}. Intralayer carbon interactions were described by the second-generation REBO potential~\cite{REBO2002}, Pb--Pb interactions by an embedded-atom potential~\cite{WangPb2018}, and interlayer C--C and C--Pb interactions by a 12--6 Lennard-Jones potential with a 1.2~nm cutoff ($\sigma_{\rm CC} = 3.40$~\AA, $\epsilon_{\rm CC} = 2.40$~meV, and $\sigma_{\rm CPb} = 3.37$~\AA, $\epsilon_{\rm CPb} = 19.64$~meV, from Lorentz--Berthelot combination rules)~\cite{Li2016,CHARMM2009,Heinz2008}. The bottom graphene layer was tethered along $z$ by harmonic springs (100~N/m) and coupled to a Langevin thermostat at 5~K (damping time 2~ps). All other atoms evolved without a thermostat during production. The time step was 1~fs.

For the energy profiles, the island was held at a fixed orientation by removing the torque about its center of mass at every step, while remaining free to translate. Each configuration was relaxed at 5~K for 1~ns, annealed at 200~K for 250~ps, quenched to 5~K over 5~ns, equilibrated for 2.5~ns, and sampled over 2~ns of production. Reported energies are time averages. During production only the bottom graphene layer is thermostatted, so the kinetic energy left by the preceding stage relaxes slowly; total energies are therefore corrected for the excess kinetic energy of each run, $E^{*} = \langle E_{\rm p}\rangle - 0.97\,(\langle E_{\rm k}\rangle - \tfrac{3}{2}Nk_{\rm B}T)$ (\edR{Sec.~S9}). In the control simulations, all carbon atoms were tethered along $z$ by harmonic springs of stiffness $k$ throughout the protocol. For the rotational dynamics, islands were released at $14^\circ$ from the equilibrated configuration, with the center-of-mass linear momentum removed to suppress drift, and evolved for 10~ns. Five trajectories (differing in thermostat seed and starting configuration; two of the 17.5~nm island share the seed, and only one of them is used) were run for each of five island sizes (contact areas 156--396~nm$^2$), and the orientation angle was fitted to a damped harmonic oscillator (\edR{Sec.~S15}). Full details are given in \edR{Secs.~S8 and S9}.

\begin{acknowledgments}
 We acknowledge grants PID2023-149106NB-I00 (I.B., B.V.-B., and R.C.), PID2023-147067NB-I00 (J.J.M.), and PID2024-157536NB-C21 (O.G.V. and J.G.V.), funded by MICIU/AEI/10.13039/501100011033 and by ERDF/EU; grants TED2021-132219A-I00 and CNS2023-144011 (O.G.V. and J.G.V.), funded by MICIU/AEI/10.13039/501100011033 and by the European Union NextGenerationEU/PRTR; grant PRE2021-098139 (R.C.), funded by MICIU/AEI/10.13039/501100011033 and by ESF+; and grants CEX2023-001316-M (Mar\'{i}a de Maeztu Programme for Units of Excellence in R\&D), CEX2024-001445-S (Severo Ochoa Centres of Excellence; O.G.V. and J.G.V.), and PID2020-113722RJ-I00 (O.G.V. and J.G.V.), funded by MICIU/AEI/10.13039/501100011033. We also acknowledge the Comunidad de Madrid and the Spanish State through the Recovery, Transformation and Resilience Plan [Materiales Disruptivos Bidimensionales (2D) (MAD2DCM)-UAM Materiales Avanzados], with Next Generation EU funds from the European Union; the Comunidad de Madrid ``Talento Program'' (Project No. 2020-T1/ND-20306; O.G.V. and J.G.V.); and the BBVA Foundation through the Fundamentos Program 2024 (``Artificial Quantum Matter: From 2D Materials to Spin Lattice Systems''). B.V.-B. acknowledges funding from the Spanish Ministerio de Universidades through the PhD grant FPU2022/03675, and O.G.V. acknowledges support from SECIHTI, Mexico [BP-PM-20250820125614477-12976863]. The authors gratefully acknowledge the computer resources at Picasso, Finisterrae-III, and MareNostrum and the technical support provided by the Universidad de M\'alaga, CESGA, and Barcelona Supercomputing Center under Activities FI-2024-3-0009, FI-2025-2-0056, FI-2025-3-0063, FI-2025-3-0029, FI-2026-1-0039, and FI-2026-1-0080.

I.B. and J.G.V. supervised the project.
R.C. and I.B. performed the experiments and first observed the spontaneous rotation.
B.V.-B. contributed to the experimental measurements.
J.-Y.V. and P.M. prepared graphene samples and contributed to the experimental measurements.
R.C. performed the statistical and Novaco--McTague analyses.
O.G.V. performed all numerical simulations and analyzed the results with the help of J.G.V.
J.G.V. and J.J.M. developed the continuum model, and I.B. contributed to the theoretical analysis.
All authors discussed the results.
O.G.V., R.C., J.J.M., I.B. and J.G.V. wrote the manuscript with input from all authors.
\end{acknowledgments}

\section*{Data availability}
The data supporting this study, including the STM angle measurements, the LAMMPS inputs and structures, the simulated energies and trajectories, and the analysis scripts, are openly available in Zenodo at \url{https://doi.org/10.5281/zenodo.24540468}.

\bibliography{Bibliography}
%


\end{document}


\emergencystretch=3em
\newpage

\noindent\textbf{This document includes the following:}

\begingroup
\renewcommand{\labelenumi}{\textbf{S\theenumi.}}
\begin{enumerate}
 \item \hyperref[sec:setup]{\textbf{Experimental setup.}}
 \item \hyperref[sec:sample]{\textbf{Sample preparation and characterization.}}
 \item \hyperref[sec:pb-deposition]{\textbf{Pb deposition and nanoislands.}}
 \item \hyperref[sec:manipulation]{\textbf{Nanoisland mechanical manipulation method using the STM tip.}}
 \item \hyperref[sec:stats]{\textbf{Statistical analysis of the island–substrate alignment.}}
 \item \hyperref[sec:77K]{\textbf{Experiments at higher temperatures.}}
 \item \hyperref[sec:nm]{\textbf{Novaco--McTague analysis of the Pb(111)/graphene interface.}}
 \item \hyperref[sec:model]{\textbf{Atomic level model and force field.}}
 \item \hyperref[sec:protocols]{\textbf{ Molecular dynamics protocol.}}
 \item \hyperref[sec:extended]{\textbf{Energy landscapes for extended systems.}}
 \item \hyperref[sec:twisted]{\textbf{Energy landscapes for twisted systems.}}
 \item \hyperref[sec:outofplane]{\textbf{Out-of-plane displacements in graphene structures under different alignments.}}
 \item \hyperref[sec:force]{\textbf{Force and torque: atoms in the lower layer of the Pb nanoisland.}}
 \item \hyperref[sec:torque]{\textbf{Calculation of torque as a function of radial distance.}}
 \item \hyperref[sec:damped]{\textbf{Damped harmonic oscillator behavior.}}
 \item \hyperref[sec:continuum]{\textbf{Continuum model of the flexure-mediated torque.}}
\end{enumerate}
\endgroup

\noindent\textbf{Movie S1.} Sequence of STM images (50~pA, 600~mV) of a Pb island pushed within one graphene domain and then across three grain boundaries (main text, \edR{Fig.~2a,c}), with the zigzag direction of each domain in the colors of \edR{Fig.~2b}, a reference triangle, and a scale bar.

\noindent\textbf{Movies S2--S6.} Simulated rotational relaxation of Pb islands with long edges of 10, 12.5, 15, 17.5, and 20~nm, released at $14^{\circ}$ from the zigzag direction. Each movie spans the 10~ns of the simulation, at 1.5~ns per second of video, with the same camera and colors.

\newpage

\paragraph{1.	Experimental setup.}
\label{sec:setup}

The experiments in this work were performed using a custom-made low-temperature scanning tunneling microscope (LT-STM) operating under ultra-high vacuum (UHV) conditions, with measurements and manipulations carried out at temperatures of $T_{tip} \approx 3.0$ K and $T_{sample} \approx 4.5$ K for tip and sample, respectively.\cite{Ugeda2010} 

The entire workflow (sample preparation, Pb deposition, imaging, manipulation) was performed within the same UHV system. This is essential for achieving a clean, highly controlled environment to make sure our observations are intrinsic to the system we are studying rather than artifacts resulting from external contaminants. 

Topography images were obtained using the constant-current mode. Tungsten, PtIr, and Pb-terminated STM tips were used throughout the experiments. All STM data were acquired and processed using the WSxM software.\cite{horcas_span_2007} For the atomic-resolution insets of the green and red domains in Fig. 2b, a FFT filter was applied to suppress the long-wavelength (low spatial frequency) graphene-graphene moiré modulation. This substrate moiré arises from the interlayer twist between graphene layers (\hyperref[sec:sample]{\edR{Section~S2}}), and leaves the angular energy landscape qualitatively unchanged (\hyperref[sec:twisted]{\edR{Section~S11}}, \edR{Fig.~\ref{fig:moire_graphene}}).

\cleardoublepage

\paragraph{2.	Sample preparation and characterization.}
\label{sec:sample}

The substrate was multilayer graphene grown by thermal decomposition—graphitization—of the carbon face of 6H-SiC. Before the graphitization process begins, the SiC substrate is etched using an Ar/H$_2$ gas mixture to improve surface quality. The substrate was then held in a graphite crucible inside a radiofrequency (RF) furnace and heated to $\sim$1600~°C under an argon atmosphere ($\sim$1 bar Ar) for roughly 30 minutes. At these temperatures, silicon sublimes preferentially from the surface, leaving behind the excess carbon, which reorganizes into graphene layers. For further details on the method consult \cite{KUMAR2016,Huder2016}.

This procedure produces several layers of graphene with large single-crystal domains, typically 100-500 nm wide, of different crystallographic orientations. A key feature of growth on the C-face is that the layers stack with substantial rotational disorder. These arbitrary twist angles electronically decouple the $\pi$ bands, so the surface layers behave as nearly neutral, isolated monolayer graphene with very low residual electron doping ( $<3\cdot 10^{11}$~cm$^{-2}$) \cite{varchon_rotational_2008, mallet_role_2012}. We assess the rotational disorder between the topmost layers by looking at the generated moiré patterns, which are present in the sample with a wide range of periodicities depending on the twist angle, as given by the expression \cite{varchon_rotational_2008, pong_review_2005, Brihuega2012}:

$$L= \frac{a_{Gr}}{2\, \sin{(\theta/2)}}$$

Where $L$ is the moiré length, $a_{Gr} = 2.46$ \AA{} is the graphene lattice periodicity and $\theta$ is the twist angle.

\cleardoublepage

\paragraph{3.	Pb deposition and nanoislands.}
\label{sec:pb-deposition}

Lead (Pb) was deposited by evaporation directly onto the graphene surface under UHV conditions at room temperature, at a rate of 0.5–2.0 monolayers per minute (ML/min), monitored with a quartz microbalance, for a total coverage of $\approx 2$ ML. Deposition was performed in situ within the same UHV system used for growth and STM imaging, ensuring a clean Pb-graphene interface. Pb grows in the Volmer-Weber (island) \cite{EVANS_epitaxial_growth} mode: it spontaneously nucleates into single-crystal nanoislands with triangular to hexagonal contours, randomly distributed on the surface, with typical heights of 1.4--13 nm and lateral sizes of 10-200 nm. The height of the islands translates to a thickness of roughly 5-45 ML by dividing their height by the Pb $\langle111\rangle$ interlayer distance (2.86 \AA{} \cite{Klug1946}) and rounding to the integer value \cite{Cherkez2018}.

The interaction between Pb and graphene is very weak, having a diffusion barrier on the order of 10 meV \cite{Hupalo2011, Liu2013}, and the growth is mainly dominated by the cohesive interaction between Pb atoms. As a result, deposited Pb atoms move rapidly to the islands, forming no wetting layer and leaving the surface of graphene bare in between the islands, as our atomic resolution images show.

\begin{figure}[H]
\renewcommand{\figurename}{{\bf Figure}}
\includegraphics[width=1.0\columnwidth]{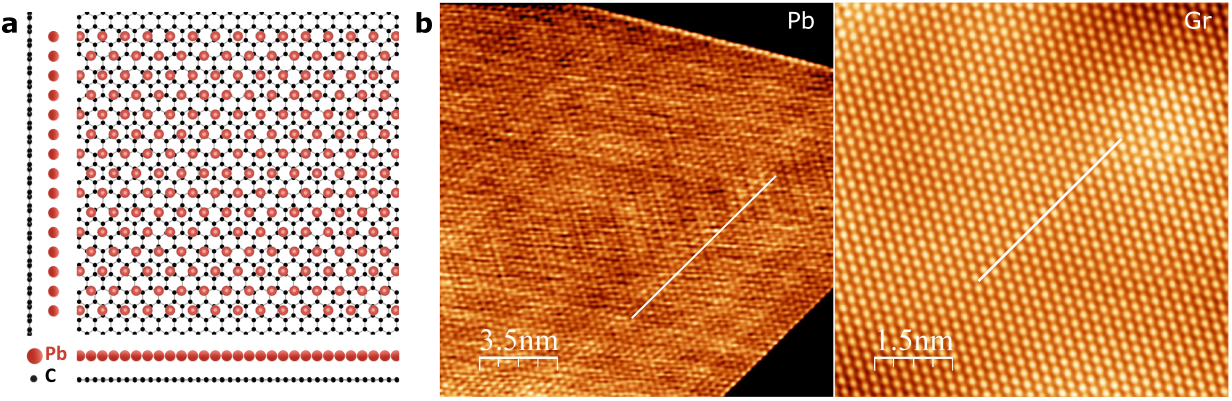}\\
\caption{
\textbf{Pb-Gr incommensurability and alignment.} 
\textbf{(a)} Ball model of a Pb(111) layer (red) on graphene (black) illustrating the incommensurate registry. 
\textbf{(b)} Atomic-resolution STM image of a Pb island's surface and of the underlying graphene, acquired consecutively over the same region under identical calibration. The white lines mark the direction of the close-packed atomic rows, running parallel to the island edges, and of the graphene zigzag direction, respectively; showing they are all mutually aligned. Tunneling parameters: $I$ = 1.3 nA, $V$ = 1.3 mV (Pb); $I$ = 540 pA, $V$ = 6 mV (graphene).
}
\label{fig:pb-gr_incomm}
\end{figure}

\begin{figure}[H]
\renewcommand{\figurename}{{\bf Figure}}
\includegraphics[width=0.90\columnwidth]{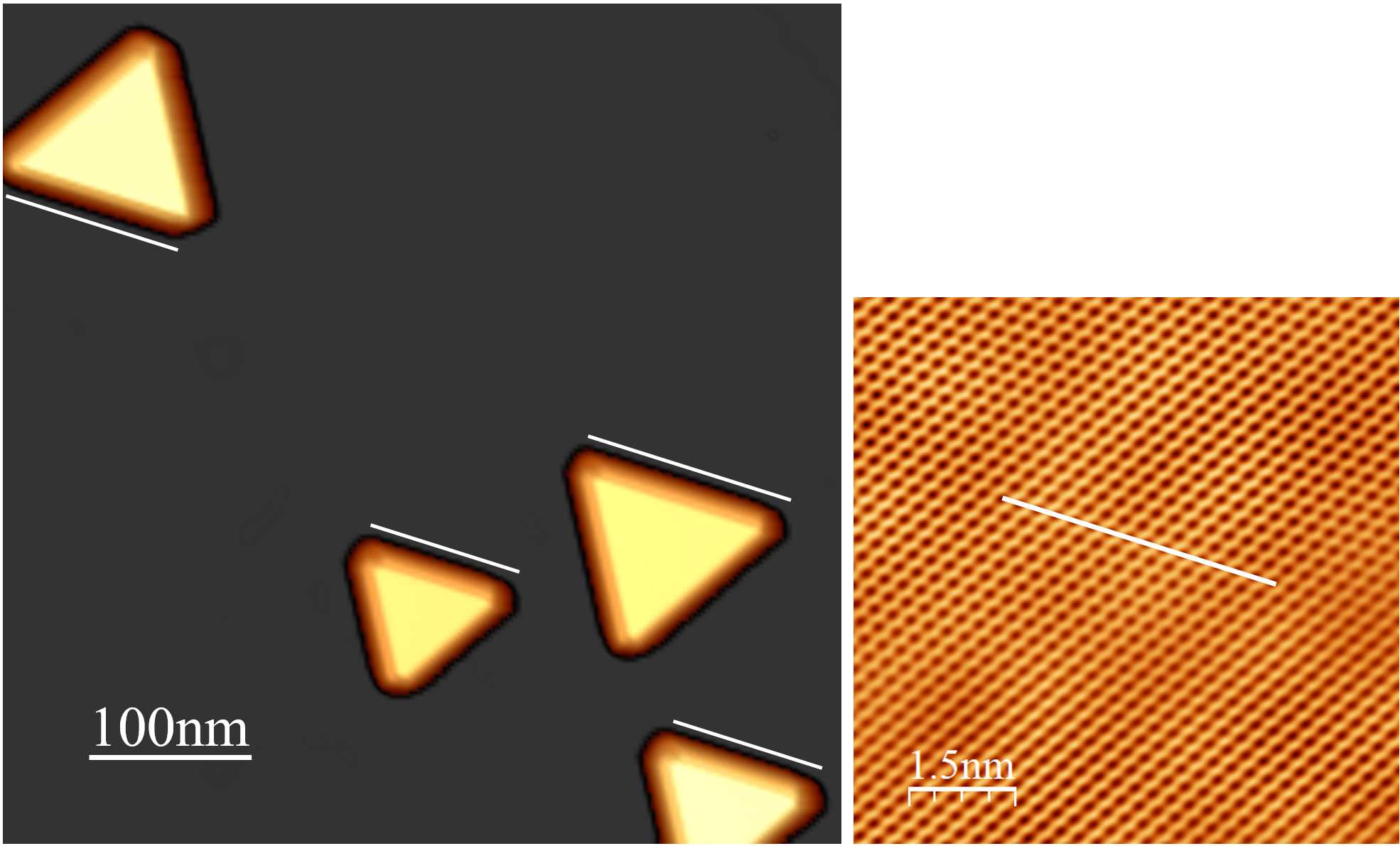}\\
\caption{
\textbf{Same domain, same orientation.} 
\textbf{(a)} Large-scale STM topography image showing four triangular Pb islands within the same graphene domain. The solid white lines mark the orientation of the islands, their parallelism shows that all islands share the same alignment. \textbf{(b)} Atomic-resolution STM image of the underlying graphene lattice; the white line marks the zigzag direction, which matches the orientation of the islands in (a). Tunneling parameters: $I$ = 50 pA, $V$ = 600 mV for the large-scale image and $I$ = 500 pA, $V$ = 6 mV for the graphene image.    
}
\label{fig:orientation}
\end{figure}

The islands are face-centered cubic (fcc) crystals in the shape of a truncated octahedron lying on the (111) face. The trigonal symmetry of the (111) plane accounts for the observed triangular-to-hexagonal contours, depending on the degree of truncation. Atomic resolution STM (\edR{Fig.~\ref{fig:pb-gr_incomm}b}; \edR{Fig.~\ref{fig:orientation}}) confirms that the atomic rows of the Pb lattice run parallel to the island edges, so that the crystallographic orientation of each island can be read directly from its contour. This is consistent with the Wulff construction for fcc(111) crystals, in which the $\{111\}$ and $\{100\}$ lateral facets intersect the interface plane along the close-packed $\langle110\rangle$ directions. 

During deposition, Pb islands grow with the edges aligned with the zigzag direction of the underlying graphene domain (\edR{Fig.~\ref{fig:pb-gr_incomm}b}). This is the norm for all islands, regardless of size and height (\edR{Fig.~\ref{fig:orientation}}), with the sole exception of islands pinned to extended graphene defects, such as wrinkles. \cite{varchon_rotational_2008} 

Thermal drift at 4 K is small but nonzero. To ensure angular accuracy, topography images of the Pb islands and the graphene substrate are taken consecutively with the same calibration. Furthermore, measuring a consistent lattice periodicity along the three equivalent lattice directions of graphene rules out residual scan distortion. The island edge direction is extracted by manual line fitting; the graphene zigzag direction is extracted by both manual line fitting and FFT.

The lattice parameter of Pb(111) is $a_{Pb} = 3.50$ \AA{} \cite{Klug1946, Cherkez2018}, compared to $a_{Gr} = 2.46$ \AA{} for graphene, giving a lattice mismatch of $a_{Pb}/a_{Gr} \approx 1.42$. Because this ratio is strongly incommensurate, no rigid rotation or small strain can bring the two lattices into coincidence over an extended contact area.

\cleardoublepage

\paragraph{4.	Nanoisland mechanical manipulation method using the STM tip.}
\label{sec:manipulation}

The manipulation of Pb nanoislands is achieved using the tip of the STM to physically push them. This allows us to displace the islands over several hundred nanometers in any direction with nanoscale precision. The manipulation process consists of the following controlled sequence:

First, set the tip within tunnelling distance to the graphene. Standard setpoint tunnelling parameters can be used for this purpose: $I_t = 50$ pA, $V_{bias} = 600$ mV were typically used for tunneling current and bias voltage respectively. Second, the feedback loop is opened and the bias voltage is set to $\sim 0$ mV. Third, the tip is moved laterally, parallel to the graphene surface, toward the island at a speed of $\sim 100$ nm/s. Because under standard tunneling conditions the tip apex sits closer to the graphene surface than the height of the island, the tip reaches the island’s edge as it advances and makes soft contact with it, pushing it ahead. Fourth, the tip continues moving until the island reaches its chosen new position. Finally, the tip is retracted, leaving the island in its new location, and the initial tunneling feedback conditions are restored.

The manipulation procedure imposes no requirements beyond those of routine imaging: the tip must be stable and free of loosely bound material. No specific apex preparation is required, and reconditioning between successive manipulations is generally unnecessary because the tip changes little during the process. If minor degradation occurs, the tip can be restored by gently indenting it into a Pb island.

The outcome of the manipulation is likewise insensitive to the exact apex geometry. Because the tip is advanced laterally into the side of the island with the feedback loop open, the island is displaced by mechanical contact regardless of the precise shape of the object pushing it. Manipulations performed with W, PtIr or Pb-coated tips gave indistinguishable results, both in the procedure itself and in the final island orientation.

\begin{figure}[H]
\renewcommand{\figurename}{{\bf Figure}}
\includegraphics[width=1.0\columnwidth]{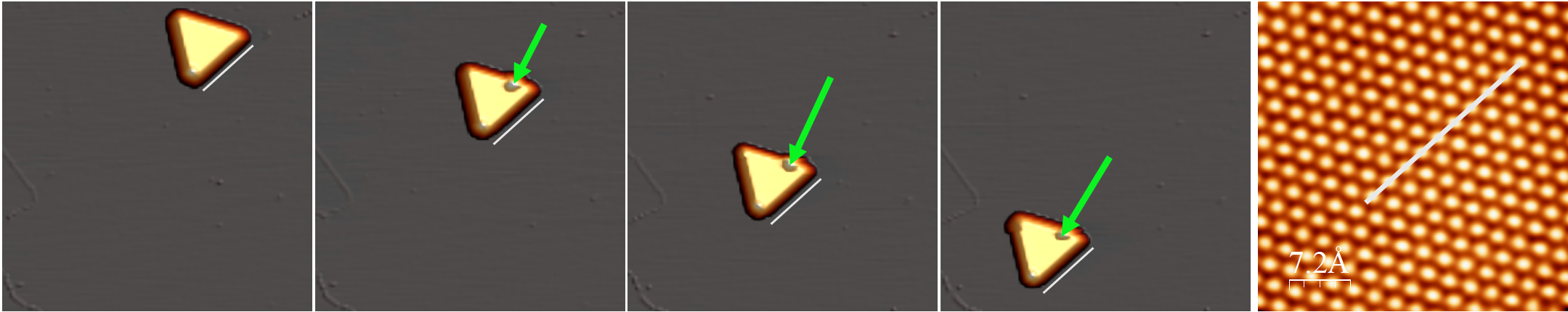}\\
\caption{
\textbf{Intradomain manipulation.} 
Sequence of consecutive STM topography images showing repeated lateral manipulations of a single triangular Pb island within one graphene domain and a final atomic-resolution image of the underlying graphene lattice. Solid white lines mark the orientation of the island in the manipulation panels and the graphene zigzag direction in the final image. In each panel, the green arrow indicates the point of contact where the tip pushed the island, with the arrow direction and length indicating the direction and magnitude of the displacement. Throughout the entire sequence the island slides as a rigid unit without rotating, preserving the original alignment with the underlying graphene lattice. Tunneling parameters: $I$ = 50 pA, $V$ = 600 mV for the manipulation images and $I$ = 1.3 nA, $V$ = 120 mV for the atomic-resolution graphene zoom-in.
}
\label{fig:4step_manipulation}
\end{figure}

\begin{figure}[h!]
\renewcommand{\figurename}{{\bf Figure}}
\includegraphics[width=0.8\columnwidth]{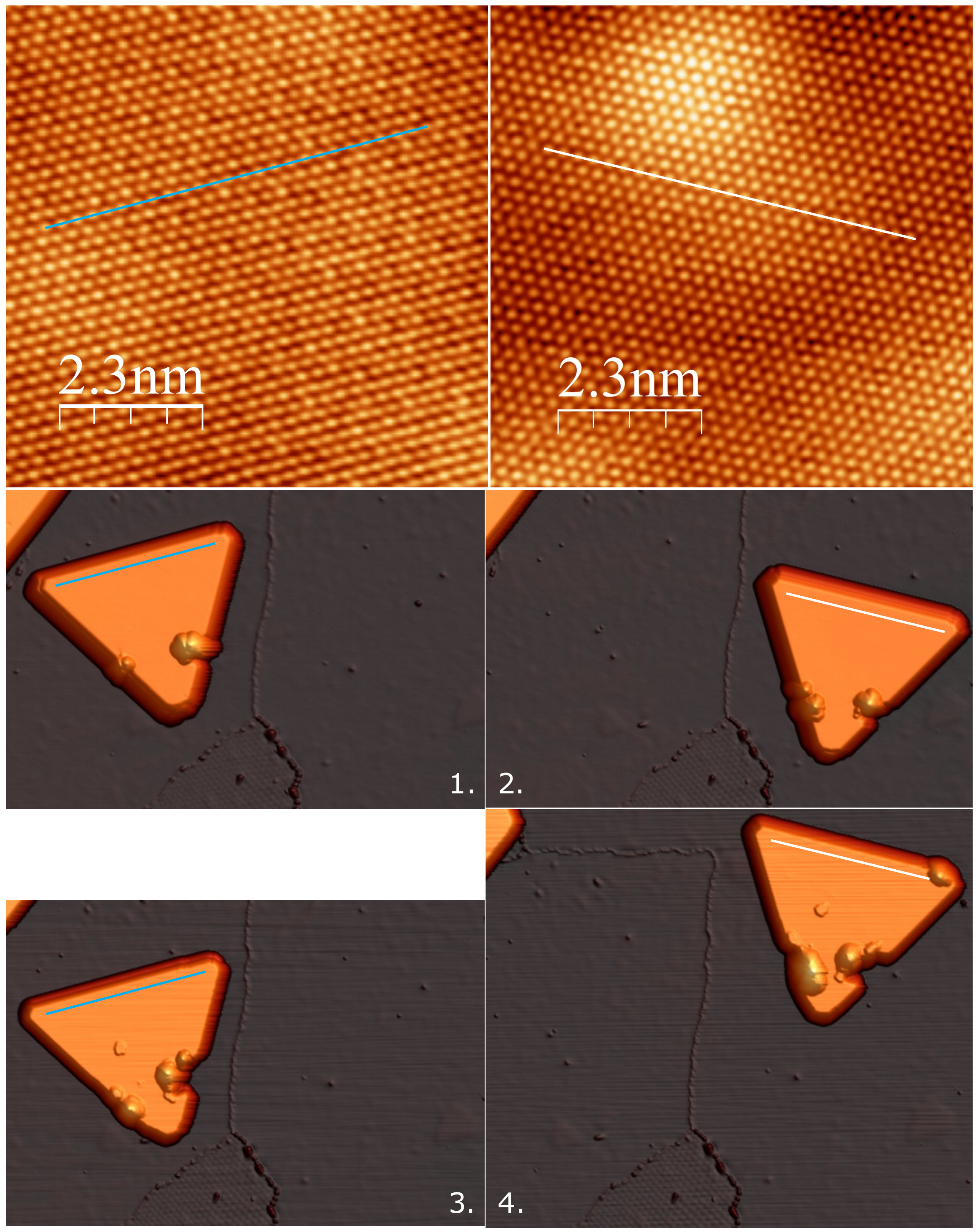}\\
\caption{
\textbf{A single Pb island reversibly re-aligns to the local zigzag direction on either side of a graphene grain boundary.} 
(Top) Atomic-resolution STM images of the two graphene domains involved in the sequence: left domain ($I=0.542$~nA, $V=6$~mV) and right domain ($I=1.057$~nA, $V=113$~mV).
The cyan and white lines mark the zigzag direction of each domain, which are misoriented by $29^{\circ}$. (1--4) Consecutive STM images
($I=50$~pA, $V=600$~mV) of the same $60$~nm triangular Pb island after
successive lateral manipulations across the boundary.
The line drawn on the island marks the same island edge throughout and follows the color code of
the domain it currently occupies. In every frame the edge lies along the local zigzag
direction, and the island recovers the same absolute orientation each time it returns to a
given domain. All images were
acquired at $4.5$~K.
}
\label{fig:GBmanip}
\end{figure}

\begin{figure}[H]
\renewcommand{\figurename}{{\bf Figure}}
\includegraphics[width=0.95\columnwidth]{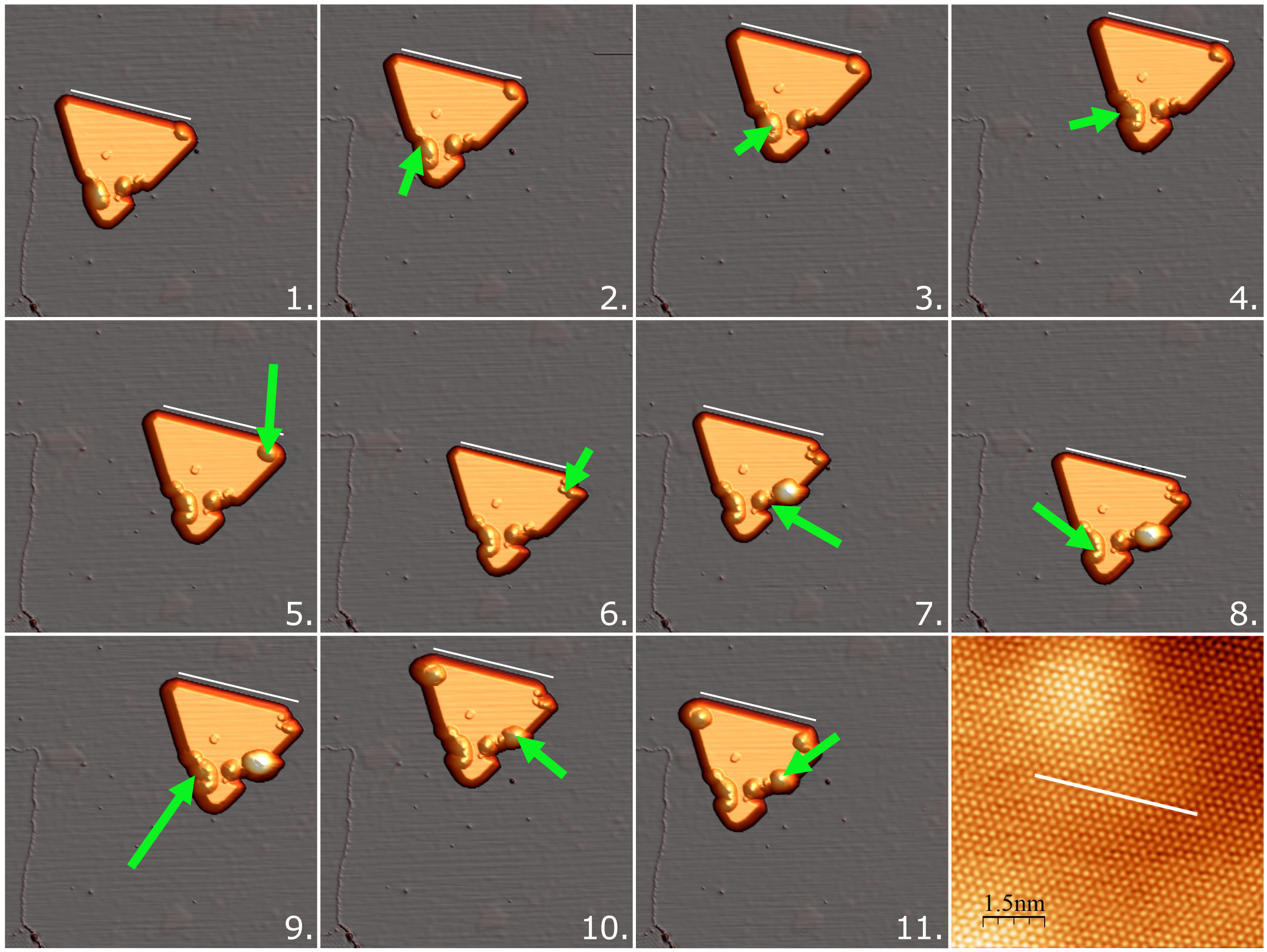}\\
\caption{
\textbf{Repeated intradomain manipulation introducing border deformation.} 
Sequence of consecutive STM topography images showing repeated lateral manipulation of a single triangular Pb island within one graphene domain and a final atomic-resolution image of the underlying graphene lattice. Solid white lines mark the orientation of the island in the manipulation panels and the graphene zigzag direction in the final image. In each panel, the green arrow indicates the point of contact where the tip pushed the island, with the arrow direction and length indicating the direction and magnitude of the displacement. The manipulation leaves minor traces at the contact point in the form of dents or protrusions. Nevertheless, throughout the entire sequence the island slides as a rigid unit without rotating, preserving its original alignment with the underlying graphene lattice, even when pushed at the corners. Tunneling parameters: $I$ = 50 pA, $V$ = 600 mV for the manipulation images and $I$ = 1.0 nA, $V$ = 110 mV for the atomic-resolution graphene image.
}
\label{fig:11step_manipulation}
\end{figure}

If pushed within a single graphene domain, the island slides as a rigid unit without rotating, maintaining its original alignment with the underlying lattice (see \edR{Fig.~\ref{fig:4step_manipulation}}; \edR{Fig.~\ref{fig:11step_manipulation}}). However, when pushed across a grain boundary into a differently oriented graphene domain, it will automatically rotate to align its edges with the lattice of the new domain. The process is deliberate, reversible, and repeatable: 
an island pushed back and forth across the same grain boundary recovers the same absolute orientation on each domain every time it returns to it (\edR{Fig.~\ref{fig:GBmanip}}), which rules out any cumulative or history-dependent contribution to the observed angle.

During manipulation no topographic signal is recorded, as the feedback loop is open and tip height remains fixed. The configuration of the island is known only from the topography images acquired before and after each push, and all statements about its motion are therefore inferences from successive images rather than observations of its trajectory. In particular, the statement that an island pushed within a single domain slides as a rigid unit without rotating means that its orientation is unchanged between the images taken before and after the manipulation; transient rotations while the tip is in contact cannot be excluded. Likewise, when an island is pushed across a grain boundary, the new orientation is already present in the first image acquired after tip retraction. 
Since at least a few seconds elapse between retraction and imaging, this places an upper bound of that order on the reorientation time. The relaxation times of tens of nanoseconds obtained in the simulations (main text, \edR{Fig.~4a}, and \hyperref[sec:damped]{\edR{Section~S15}}) lie eight orders of magnitude below this bound, so the measurements are compatible with the simulated dynamics but cannot trace them.

The manipulation procedure may leave a minor trace at the tip–island contact point. For successive manipulations, we normally reuse this point to localize any modification and preserve the island’s structural integrity (see \edR{Fig.~\ref{fig:4step_manipulation}}). Conversely, the ability to modify selected regions of the island edge allowed us to test the robustness of self-alignment against edge disorder. In the sequence of STM images shown in \edR{Figs.~\ref{fig:11step_manipulation} and \ref{fig:GBmanip}}, we deliberately reshaped the island boundary through consecutive manipulations at different tip-contact positions. We first moved the Pb island repeatedly across a grain boundary to demonstrate the reversibility of the self-alignment process (\edR{Fig.~\ref{fig:GBmanip}}). We then performed numerous manipulations within a single domain (\edR{Fig.~\ref{fig:11step_manipulation}}), progressively altering the island’s initially triangular shape while leaving one edge intact as an orientational reference. Throughout this process, the island remained aligned with the graphene zigzag direction within our experimental resolution, demonstrating that self-alignment is robust against substantial changes in island shape and edge disorder.

A similar manipulation protocol can be used to induce rotation within a single graphene domain. In this case, the tip is brought into contact at a vertex of a large island rather than along an edge, maximizing the torque about the island’s center of mass. The parameters are the same as for the push: the feedback loop is opened at the scanning height (50~pA, 600~mV), the bias is set to $\sim$0~mV, and the tip moves at $\sim$100~nm/s, aimed at the vertex. As shown in Fig. 4b of the main text, this manipulation produced a discrete 60° rotation between two symmetry-equivalent aligned orientations, rather than a rigid translation, in an island of $\approx$120~nm. This is our only clear example of a rotation by impact within a domain; smaller islands struck in the same way may simply translate, and we do not infer a size threshold or a mechanism. This is the smallest rotation that restores an equivalent registry with graphene and here can be clearly identified by using the small imperfection localized at one vertex of the island’s triangular contour as a reference.

\cleardoublepage

\paragraph{5.	Statistical analysis of the island–substrate alignment.}
\label{sec:stats}

Here we describe how the twist angle between the Pb islands and the graphene lattice was measured, and how the value $\langle \Delta\theta \rangle = 0.0^\circ \pm 0.4^\circ$ was obtained.

For each island we define the twist angle $\Delta\theta = \theta_{island} - \theta_{zigzag}$. Here $\theta_{island}$ is the direction of a close-packed $\langle110\rangle$ island edge, obtained by fitting a straight line to the edge in a large-scale topography image, and $\theta_{zigzag}$ is the zigzag direction of the graphene domain underneath, obtained from an atomic-resolution image of the same region and its FFT. 
Both lattices are six-fold symmetric, so $\Delta\theta$ is defined modulo $60^\circ$ and folded to the interval [$-30^\circ$, $30^\circ$).  

We analyzed 239 measurements on 42 islands, distributed over 38 crystallographically distinct graphene domains and 9 samples, all at $\approx4.5$ K. Of 284 measurements, 45 were excluded: 24 on three islands with adsorbates; 9 on an island anchored to a large defect at a grain boundary; 4 on islands caught at a grain boundary in an intermediate orientation ($-7^{\circ}$, $-4^{\circ}$, $+1^{\circ}$, and $+2^{\circ}$); 2 on islands in contact with each other; and 6 on a domain of uncertain orientation. Including the four boundary-pinned measurements leaves the mean unchanged ($-0.02^{\circ} \pm 0.04^{\circ}$), but raises the repeatability from $0.39^{\circ}$ to $0.70^{\circ}$. The orientation of the graphene lattice was measured on unfiltered images whenever the atomic lattice was resolved, and otherwise after a Fourier filter that keeps only the lattice peaks. Angles are read with the WSxM angle tool, which returns integer degrees; when two readings of the same graphene lattice differ by $1^{\circ}$, we take their mean, so a few zigzag directions fall on half degrees (15 measurements on three domains). 188 of the 239 measurements are exactly zero. The uncertainty we quote is not the reading step but the measured repeatability, $0.39^{\circ}$. As lateral size we take the upper edge of a lateral facet, a lower bound on the size of the contact. 
Because several islands were manipulated across grain boundaries, the same island can appear on different domains. We therefore take the island–domain configuration as the statistical unit ($N=59$ in total). Each configuration was measured 1--30 times (4.1 on average), and 38 of them at least twice.  

\begin{figure}[H]
\renewcommand{\figurename}{{\bf Figure}}
\includegraphics[width=0.80\columnwidth]{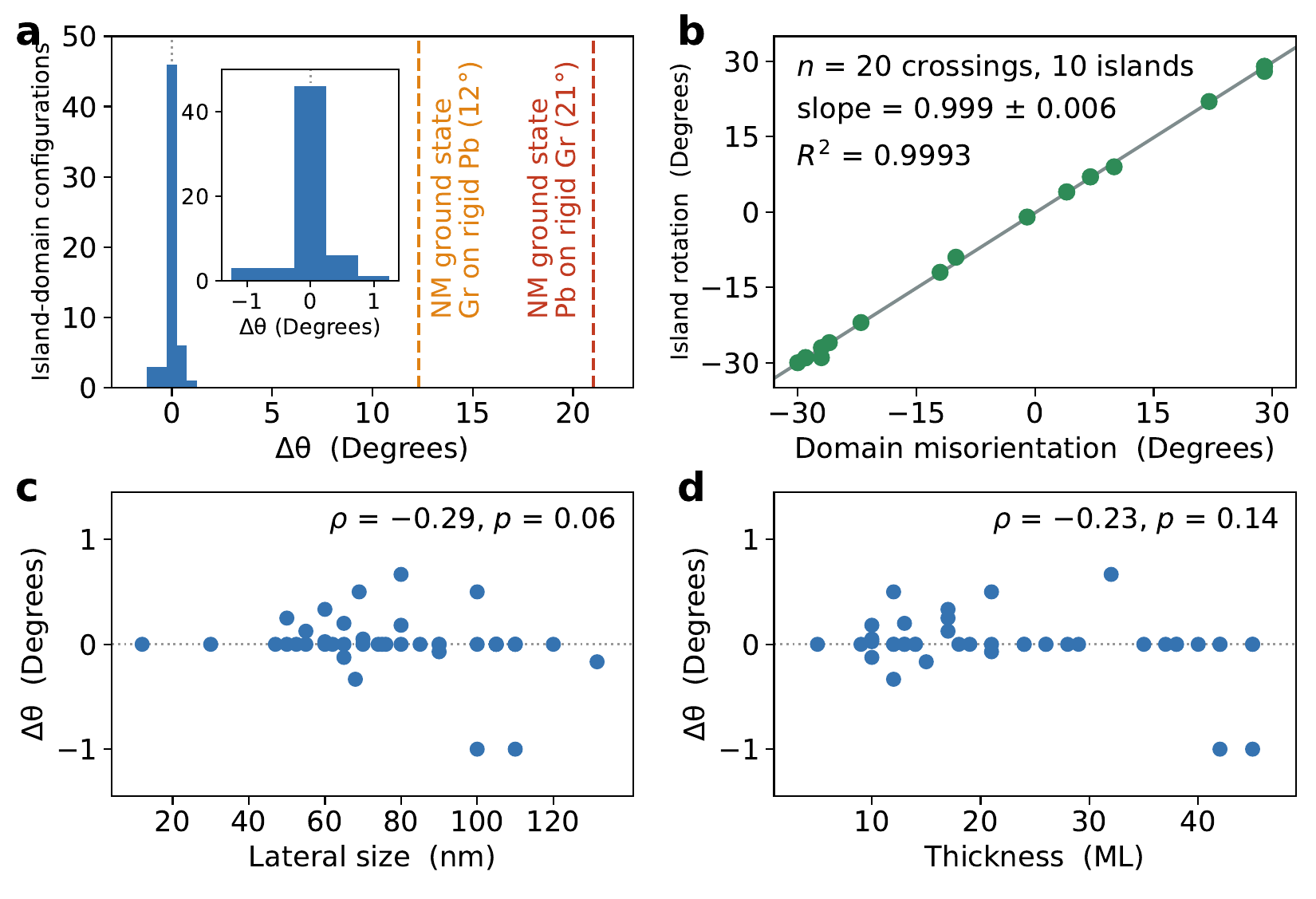}\\
\caption{
\textbf{Statistics of the island–zigzag alignment.} 
\textbf{(a)} Distribution of the twist angle $\Delta\theta$ between the Pb island edges and the local graphene zigzag direction, for 59 island–domain configurations (42 islands on 38 domains; 239 measurements). Bin width $0.5^\circ$. The dashed lines mark the Novaco–McTague ground states at $21^\circ$ and $12^\circ$ (\hyperref[sec:nm]{\edR{Section~S7}}). Inset: magnified view of the central region.  
\textbf{(b)} Rotation executed by an island pushed across a grain boundary, versus the misorientation between the two domains, for 20 crossings on 10 islands. The grey line is the identity; a linear fit gives a slope of $0.999 \pm 0.006$ with R$^2$ = 0.9993 over misorientations spanning $-30^\circ$ to $+29^\circ$.
\textbf{(c, d)} Twist angle versus island lateral size and thickness, one point per island (average over the domains it was measured on); neither correlation is statistically significant. Spearman rank coefficients $\rho$ and $p$-values are given in each panel.
Panels (a)--(d) reproduce \edR{Figs.~1d, 2d}, and 1e,f of the main text and are collected here for reference.
}
\label{fig:alignment}
\end{figure}

Measurements were first averaged within each configuration. The mean twist angle over configurations is $\langle\Delta\theta\rangle = 0.00^\circ \pm 0.04^\circ$ (mean $\pm$ s.e.m.), the median is zero, and all 59 configurations lie within $1^\circ$ of the local zigzag direction (Fig. ~\ref{fig:alignment}a).
The result does not depend on the choice of statistical unit: averaging over
islands gives $0.00^\circ \pm 0.04^\circ$, and averaging over domains, which gives each domain equal weight irrespective of how many islands were measured on it,
gives $0.05^\circ \pm 0.04^\circ$.

The s.e.m. is about ten times smaller than the repeatability of the procedure, $0.39^\circ$, obtained from the configurations measured more than once. We therefore quote the repeatability, rounded to $0.4^\circ$, as the overall uncertainty:

\begin{equation*}
    \boxed{\langle \Delta\theta \rangle = 0.0^\circ \pm 0.4^\circ} 
    \qquad \text{(Measured deviation from the zigzag direction)}
\end{equation*}

This repeatability accounts for the whole of the observed spread: the dispersion among
configurations, $0.31^\circ$, is smaller than the repeatability itself, so no
island-to-island variation is resolved. Finally, $\Delta\theta$ shows no dependence on island lateral size (12--132 nm) or thickness (5--45 ML) (\edR{Fig.~\ref{fig:alignment}c,d}). No significant correlation is found with either lateral size or thickness (Spearman $\rho = -0.29$, $p = 0.06$, and $\rho = -0.23$, $p = 0.14$, respectively); the marginal Pearson value for thickness ($p = 0.047$) is driven by the two islands at $-1^{\circ}$. 

The Novaco–McTague ground state for this interface lies at $21.0^\circ$ from zigzag (\hyperref[sec:nm]{\edR{Section~S7}}). No configuration comes within $20^\circ$ of it, so the disagreement is not quantitative but qualitative: the whole population occupies an angular window many times narrower than its distance to the predicted minimum (Fig. ~\ref{fig:alignment}a).

A second, independent test comes from the manipulations. Ten islands were pushed across grain boundaries a total of 20 times. Comparing the misorientation between the two domains with the rotation actually executed by the island gives a slope of $0.999 \pm 0.006$ and R$^2$ = 0.9993 over domain misorientations spanning $-30^\circ$ to $+29^\circ$(Fig. ~\ref{fig:alignment}b). It establishes that the orientation is dictated by the local substrate lattice and not by the growth history of the island.

\cleardoublepage

\paragraph{6.	Experiments at higher temperatures.}
\label{sec:77K}

Two distinct questions arise concerning the role of temperature. The first is whether thermal activation is required to select the equilibrium orientation. As shown in \hyperref[sec:manipulation]{\edR{Section~S4}}, an island pushed across a grain boundary reorients onto the zigzag direction of the new domain at $T_{sample} \approx 4.5$~K, where $k_BT=0.39$~meV. 
This points to a downhill relaxation from the non-equilibrium orientation determined by the shape of the potential energy landscape, a process reproduced by the simulations (main text, \edR{Fig.~4a}).

\begin{figure}[H]
\renewcommand{\figurename}{{\bf Figure}}
\includegraphics[width=.95\columnwidth]{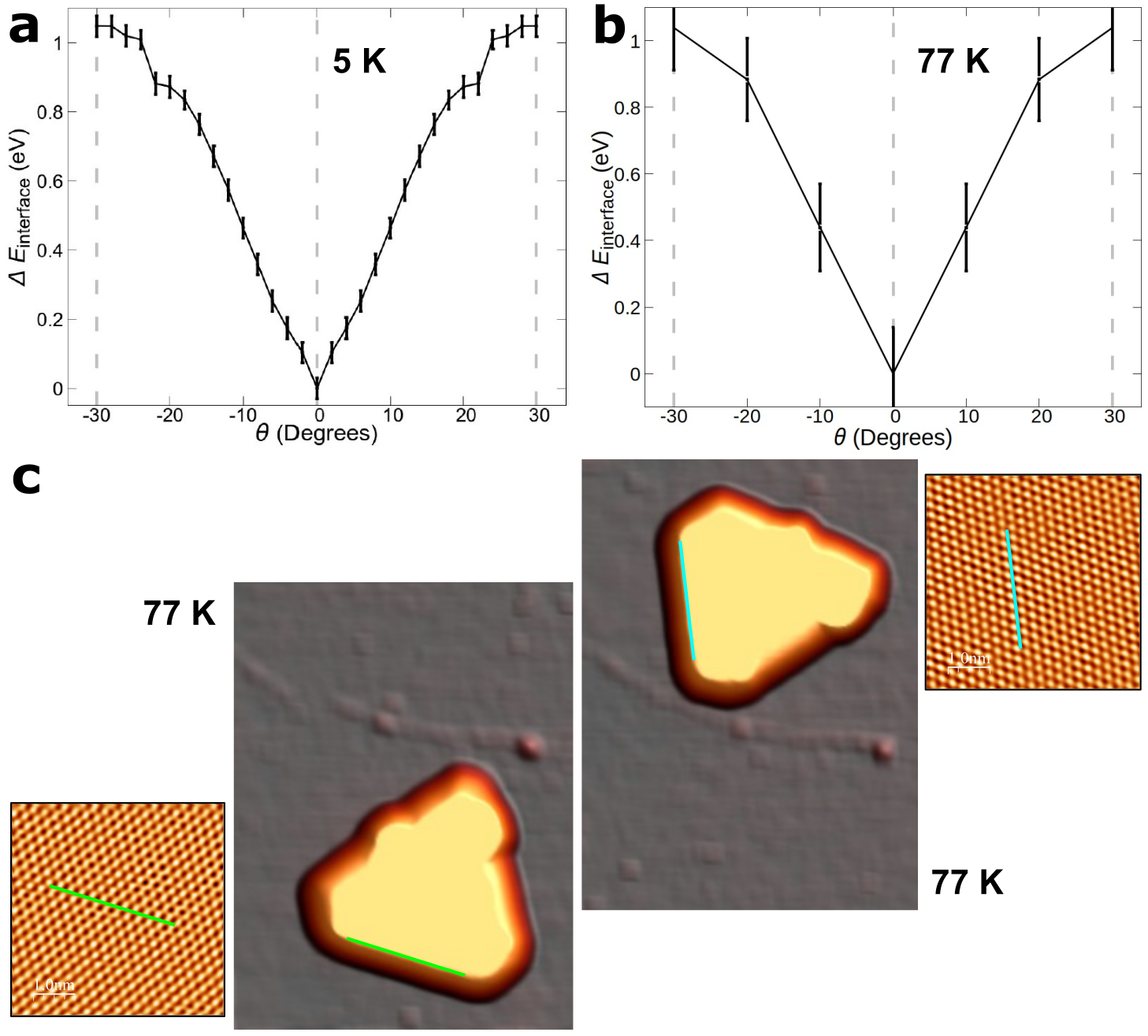}\\
\caption{
\textbf{Temperature robustness of the alignment.} 
\textbf{(a,b)} MD calculations of the change in the island-graphene interface energy component ($\Delta E_{interface}$) as a function of the nanoisland orientation angle $\theta$ at 5 K and 77 K, respectively. In both panels, $\Delta E_{interface}$ is calculated relative to the global energy minimum at $\theta = 0^\circ$, which persists clearly even at liquid nitrogen temperatures (77 K).
\textbf{(c)} STM topography images of a nanoisland captured at 77 K. Solid colored lines superimposed indicate the islands orientation and the graphene zigzag direction in the domain below the island, confirming robust zero-degree rotational alignment despite increased thermal energy. Tunneling parameters: $I$ = 50 pA, $V$ = 600 mV for large-scale images; $I$ = 874 pA, $V$ = 6 mV and $I$ = 494 pA, $V$ = 6 mV for atomic resolution insets to the left and right, respectively.
}
\label{fig:77K}
\end{figure}

The second question is whether the energy landscape itself is altered at higher temperature, for instance through differential thermal expansion, elastic softening, or larger-amplitude flexural fluctuations. To test this, we repeated the manipulation experiments at 77~K, raising the thermal energy by a factor of 17 ($k_BT$ from 0.39~meV to 6.6~meV). At that temperature, the islands remain locked to the graphene zigzag direction, and pushing an island across a grain boundary produces an immediate reorientation onto the zigzag direction of the new domain, as is the case at low temperature (\edR{Fig.~\ref{fig:77K}}~c). This is consistent with the simulated landscapes of the interfacial energy, the contribution that sets the angular selection (main text, \edR{Fig.~3b}), at both temperatures (\edR{Fig.~\ref{fig:77K}}~a,b; MD performed at 5~K and 77~K, the former consistent with the experimental temperature within the resolution of the landscape). Its global minimum at $\theta = 0^\circ$ persists at 77~K, with a well of $\sim 1$~eV for the island with 10~nm long edges, some 150 times $k_BT$ in interfacial energy, and about 90 times in total energy, which is the one that sets the torque, at that temperature. Temperature therefore neither selects nor destabilizes the aligned state over the range accessible to experiment.

\newpage

\paragraph{7.	Novaco--McTague analysis of the Pb(111)/graphene interface.}
\label{sec:nm}

The NM model treats the adsorbed monolayer as a 2D elastic medium subject to the periodic potential of a rigid substrate \cite{Novaco1977, McTague1979}. Within this framework, the interactions between the adatoms are modeled using lattice dynamics in the harmonic approximation, while the substrate exerts a static external field.

Because we have an incommensurate system, the substrate periodic potential forces the monolayer’s atoms to shift from their ideal lattice positions to find local energy minima. The NM formulation calculates the ground state of the system by minimizing the total energy, which is a balance between the energy gained by adapting to the substrate's potential wells and the elastic strain energy that it costs to deform the monolayer.

The reason the NM theory often predicts the monolayer misaligns relative to the substrate's symmetry axes comes down to a competition between longitudinal and transverse phonon modes. If the monolayer remains aligned with the substrate ($\theta = 0$), the lattice mismatch forces the monolayer to adapt through longitudinal deformations (compressions and expansions). Because the longitudinal sound velocity ($c_{L}$) in a solid is high, these compressional waves are energetically expensive. By rotating away from the symmetry direction, it can accommodate the substrate’s periodic potential via (in-plane) transverse or shear deformations instead. Since the transverse sound velocity ($c_{T}$) is generally lower than the longitudinal one, shear deformations are energetically cheaper. By rotating, the system takes advantage of the low-energy transverse modes. However, it cannot rotate indefinitely. As the rotation angle increases, the magnitude of the mismatch wavevector $\mathbf{q} = \mathbf{G} - \boldsymbol{\tau}$ between the two lattices also increases, which eventually stiffens the elastic response and increases the energy cost. The result is a minimum at an intermediate, non-symmetric angle, where the energy savings from utilizing transverse shear modes balance the penalty of increasing the mismatch wavevector. 

\begin{equation}
\label{eq:nm-theta}
\cos \theta^{NM}
  = \frac{1 + z^{2}\left(1 + 2\eta\right)}{z\left[\, 2 + \eta\left(1 + z^{2}\right)\right]}
  \qquad \text{if } \eta \geq 1/z,
\end{equation}

\noindent where $\eta = \left(c_L/c_T\right)^{2} - 1$ is the contrast between
the longitudinal and transverse sound velocities of the monolayer,
$z = \tau/G$ is the ratio of the adsorbate reciprocal-lattice vector
$\boldsymbol{\tau}$ to that of the substrate $\mathbf{G}$, and
$\theta^{NM}$ is the orientation of the adsorbate lattice relative to
the reference configuration. The rotation criterion\cite{McTague1979} can be
written equivalently as

\begin{equation}
\label{eq:nm-criterion}
c_T \leq c_L \sqrt{\frac{z}{1 + z}}, \qquad \text{or, alternatively} \qquad \eta \geq 1/z
\end{equation}

That is, a rotated ground state exists only if the transverse branch is sufficiently soft, with a threshold set by the lattice mismatch. Note the interface interaction plays no role in this limit, only the lattice mismatch and the sound-velocity ratio enter.

We now evaluate Eq.~\eqref{eq:nm-theta} for Pb(111) on graphene. Because $\theta^{NM}$ measures rotation relative to the optimal-coupling configuration rather than from an arbitrary crystallographic axis, we first establish that reference, following the construction of McTague and Novaco \cite{McTague1979}:

\begin{enumerate}

\item Fix the substrate reciprocal lattice (G) using $a_{Gr} = 2.46$ \AA{}, giving a shortest reciprocal-lattice vector $G_1 = 4\pi / (\sqrt{3}\, a_{\mathrm{Gr}}) = 2.949\ \mathrm{\text{\AA}}^{-1}$.

\item Fix the monolayer lattice constant. The $\tau$ that pairs with G is not necessarily the first monolayer reciprocal shell, but the nearest one that minimizes $|q| = |G - \tau|$.

For a triangular Pb(111) layer with $a_{Pb} = 3.50$ \AA{} \cite{Cherkez2018, Koch2025} the shells are \\
$\tau_1= 4\pi / (\sqrt{3}\, a_{Pb} )=2.073\; \mathrm{\text{\AA}}^{-1}$ \\
$\tau_2=\sqrt{3}\tau_1=3.590\; \mathrm{\text{\AA}}^{-1}$ \\
$\tau_3=2\tau_1=4.146\; \mathrm{\text{\AA}}^{-1}$ \\
...

The second star minimizes $|G - \tau|$,
\begin{equation}
\label{eq:nm-mismatch}
|G - \tau_2| = |2.949 - 3.590| \; \mathrm{\text{\AA}}^{-1} = 0.641\; \mathrm{\text{\AA}}^{-1}
\end{equation}

\noindent so that
\begin{equation}
\label{eq:nm-z}
z=\frac{|\tau_2|}{|G|}=\frac{\sqrt{3}\,a_{Gr}}{a_{Pb}}=1.2174
\end{equation}

\item $\theta^{NM}$ measures deviation from the configuration in which the adsorbate and substrate vectors are parallel. Graphene's first reciprocal star G lies at 30$^\circ$ from its zigzag rows. Since $\tau_2$ is parallel to the Pb island edges, the condition $\tau_2 \parallel G$ is met when the island edges are at 30$^\circ$ from graphene zigzag, that is, parallel to armchair. For that reason, $\theta^{NM}$ is measured with respect to the armchair direction.

\end{enumerate}

The sound velocities are obtained from the elastic tensor projected on the
(111) plane, solving Christoffel's equation
$\Gamma_{ik}(\hat n)\,\epsilon_k = \rho\,v^2\,\epsilon_i$, with
$\Gamma_{ik} = C_{ijkl}\,n_j\, n_l$ for a propagation direction
$\hat{\mathbf n}$.

For crystals with cubic symmetry such as Pb (fcc), three independent constants
suffice for the elastic tensor, namely $C_{11},\, C_{12},\, C_{44}$.
\begin{equation}
\label{eq:christoffel}
\boldsymbol{\Gamma} = \begin{bmatrix}
C_{11} n_1^2 + C_{44}(n_2^2 + n_3^2) & (C_{12} + C_{44})n_1 n_2 & (C_{12} + C_{44})n_1 n_3 \\
(C_{12} + C_{44})n_1 n_2 & C_{11} n_2^2 + C_{44}(n_1^2 + n_3^2) & (C_{12} + C_{44})n_2 n_3 \\
(C_{12} + C_{44})n_1 n_3 & (C_{12} + C_{44})n_2 n_3 & C_{11} n_3^2 + C_{44}(n_1^2 + n_2^2)
\end{bmatrix}
\end{equation}

We parameterize the propagation direction within the (111) plane as
$\hat{\mathbf n}(\varphi) = \cos \varphi\, \hat{\mathbf e}_1 + \sin \varphi\, \hat{\mathbf e}_2$,
where $\hat{\mathbf e}_1 = [1\bar10]/\sqrt2$ and
$\hat{\mathbf e}_2 = [11\bar2]/\sqrt6$.

Since (111) is not a mirror plane of $m\bar3 m$, the point group of fcc Pb, the
transverse modes are generally not polarized purely in-plane or out-of-plane.
We therefore evaluate at $\varphi = 30^\circ$
($\hat{\mathbf n} = [2\bar1\bar1]/\sqrt6$), where the in-plane transverse
velocity is unambiguous.

Adopting this direction,
\begin{equation}
\label{eq:nm-velocities}
c_L = 2468\ \text{m s}^{-1}, \qquad c_T = 1123\ \text{m s}^{-1} \qquad\Longrightarrow\qquad \eta = (c_L/c_T)^2 - 1 = 3.830
\end{equation}
We adopt the experimental constants
$C_{11} = 55.54 \; GPa,\, C_{12} = 45.42 \; GPa,\, C_{44} = 19.42\; GPa$
and $\rho = 11.60\; g/cm^3$ from the references
\cite{Waldorf1962, Thakur2025, Vold1977}. It is worth noting that, even though
the sound velocities depend on the density $\rho$, it gets cancelled in the
quotient during the calculation of $\eta$.

With $z = 1.2174$ and $\eta = 3.830$, Eq.~\eqref{eq:nm-theta} gives
\begin{equation}
\label{eq:nm-result}
\theta^{NM} = 9.0^{\circ} \qquad \text{(deviation from the armchair direction)}
\end{equation}

\noindent or equivalently
\begin{equation}
\label{eq:nm-result-zigzag}
\boxed{\ \theta^{NM} = 21.0^\circ\ }
\qquad \text{(deviation from the zigzag direction)}.
\end{equation}

The rotation criterion of Eq.~\eqref{eq:nm-criterion} is satisfied
($c_T/c_L = 0.455$, against a threshold of $0.741$), so the NM ground state is misaligned: within in-plane elasticity alone, zero twist is not the energy minimum.
\\

The exclusion of the zigzag-aligned solution is independent of whether Pb or graphene is assigned
the compliant role. Repeating the analysis with the roles inverted---graphene as
the adsorbed monolayer ($c_L/c_T = 1.60$, $\eta = 1.56$)\cite{Guerra2017} on a
rigid Pb(111) substrate---the first stars now pair, $\boldsymbol{\tau}_1$ minimizing
$|\mathbf{G}-\boldsymbol{\tau}|$, so that $z = a_{\rm Pb}/a_{\rm Gr} = 1.423$. The 
reference configuration $\boldsymbol{\tau}_1 \parallel \mathbf{G}$ now coincides 
with the zigzag alignment, the rotation criterion is again satisfied ($\eta \geq 1/z = 0.70$), 
and Eq.~\eqref{eq:nm-theta} predicts a misalignment of $\theta^{NM} = 12.3^{\circ}$ from zigzag.

Since $z$ is fixed by the lattice constants, $\eta$ is the only material parameter in
Eq.~\eqref{eq:nm-theta}, and therefore the only input on which the prediction
could be contested. Therefore it is worth establishing that no value of it recovers the
observed alignment. Softening the transverse branch increases the incentive to
rotate, but rotation also lengthens
$\tilde{q} = |\mathbf{G}-\boldsymbol{\tau}|$, a cost paid by every branch. The two effects balance at a finite angle: taking $\eta \to \infty$ in
Eq.~\eqref{eq:nm-theta} gives $\cos\theta_{\max}^{NM} = 2z/(1+z^{2})$, a ceiling set by the lattice
mismatch alone. 

In the original (rigid graphene substrate) assignment that ceiling is $11.2^{\circ}$ 
from the armchair reference, so that the predicted 
orientation cannot fall below $18.8^{\circ}$ from zigzag for any $\eta$. 
In the inverted (rigid Pb substrate) assignment the reference is the zigzag direction itself, so 
zero-degree alignment would instead require the rotation criterion to fail, Eq.~\eqref{eq:nm-criterion}. 
Since that criterion weighs shear against compressive stiffness, this amounts to demanding a graphene sheet far stiffer in shear than any reported description allows: $c_T/c_L > 0.77$, whereas no reported description of graphene exceeds $0.65$
\cite{Guerra2017,Kudin2001}.

The NM construction describes an adsorbed monolayer that relaxes in plane. A rigid, many-layer island lies outside its assumptions, and  its in-plane relaxation, although not absent, is weak (see below); the calculation above shows that even the most favorable in-plane assignment does not yield zero twist.
The aligned state is thus inaccessible to in-plane elasticity. It is selected instead by an out-of-plane channel, the flexural response of the graphene sheet, which the NM functional does not contain.
A periodic calculation without edges quantifies how weak this in-plane relaxation is. An infinite rigid Pb(111) slab of five layers lies on the graphene trilayer, with the potentials of \edR{Section~S8} for graphene and for the C--Pb interaction, in commensurate supercells strained by less than 0.5\%; the energy is minimized at $T = 0$ with each relaxation channel of the sheet activated separately. The in-plane relaxation of graphene finds its NM minimum at $8$--$13^{\circ}$, but gains only $\approx 0.004$~meV/nm$^2$, against $\approx 4$~meV/nm$^2$ in total energy for the flexural channel, which favors alignment (\hyperref[sec:continuum]{\edR{Section~S16}}). For the in-plane relaxation of Pb, the same calculation with a deformable slab and a different EAM potential~\cite{Zhou2004}, taken as an order-of-magnitude estimate, gives a minimum near $20^{\circ}$ and a gain of $\approx 0.25$~meV/nm$^2$. In-plane elasticity thus favors a misaligned state, but for this interface it is one to three orders of magnitude weaker than the out-of-plane relaxation of the graphene sheet.

\newpage

\paragraph{8.	Atomic level model and force field.}
\label{sec:model}

The molecular systems consist of three graphene layers arranged in AB stacking obtained using VMD tool \cite{VMD1996}, onto which Pb nanoislands with truncated octahedral geometry are deposited, consistent with experimental observations (see \hyperref[sec:pb-deposition]{\edR{Section~S3}})\cite{Cherkez2018,CortesdelRio2021,CortesdelRio2023}.
The nanoisland was constructed using the Atomistic Simulation Environment (ASE) Python package \cite{ASE2017}, as a truncated Pb octahedron (lattice constant 4.9508~\AA) with a (111) face normal to $z$. The islands were cut to a common height of fifteen layers ($\approx$4~nm). Their contact layers, measured on the relaxed coordinates, are hexagons with three long edges of 10.2, 12.2, 15.4, 17.8, and 20.6~nm and three short edges of 5.25~nm, except for the 12.5~nm island, whose short edges measure 6.65~nm (\edR{Table~\ref{tab:islands}}). The labels used in the text (10--20~nm) are therefore approximate long edges.

\begin{table}[H]
\caption{Dimensions of the contact layer of the simulated islands (edges between the centers of the outermost atoms; all islands are fifteen layers, $\approx$4.0~nm, high).}
\label{tab:islands}
\begin{tabular}{lcccc}
\hline
Label & Long edge (nm) & Short edge (nm) & Contact atoms & $A$ (nm$^2$) \\
\hline
10~nm (System~1) & 10.15 & 5.25 & 1470 & 155.8 \\
12.5~nm & 12.24 & 6.65 & 2205 & 234.0 \\
15~nm (System~2) & 15.39 & 5.25 & 2490 & 263.9 \\
17.5~nm & 17.84 & 5.25 & 3043 & 323.0 \\
20~nm (System~3) & 20.64 & 5.25 & 3735 & 395.9 \\
\hline
\end{tabular}
\end{table}

\begin{figure}[!ht]
\renewcommand{\figurename}{{\bf Figure}}
\includegraphics[width=0.98\columnwidth]{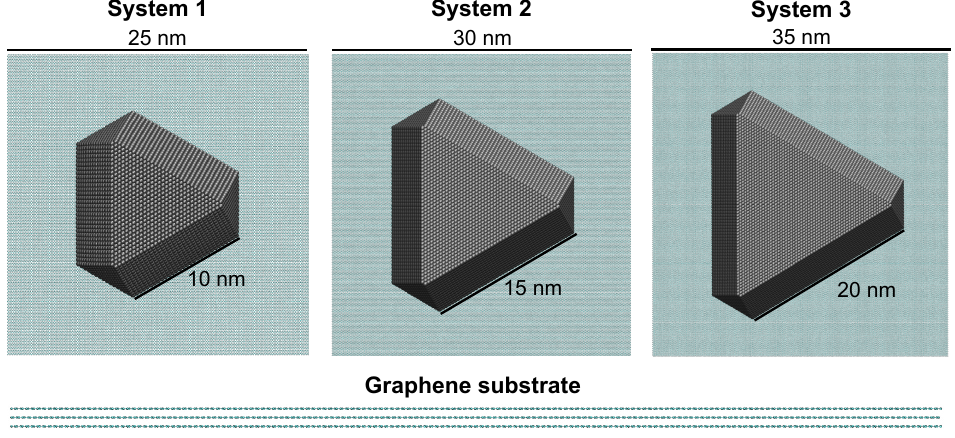}\\
\caption{
\textbf{Molecular systems.} 
Systems of different sizes (top panel) consisting of a Pb nanoisland with truncated octahedral geometry deposited on a graphene substrate composed of three layers (bottom panel).
}
\label{fig:molecular_systems}
\end{figure}

Three systems with different dimensions were considered. The energy landscapes use these three systems; the rotational dynamics (\hyperref[sec:damped]{\edR{Section~S15}}) use all five sizes of \edR{Table~\ref{tab:islands}}. 
System 1 consists of graphene layers of $25~\mathrm{nm} \times 25~\mathrm{nm}$ with a nanoisland whose long edges measure $10~\mathrm{nm}$ (see Fig. \ref{fig:molecular_systems}).
System 2 consists of graphene layers of $30~\mathrm{nm} \times 30~\mathrm{nm}$ with a nanoisland whose long edges measure $15~\mathrm{nm}$ (see Fig. \ref{fig:molecular_systems}).
System 3 consists of graphene layers of $35~\mathrm{nm} \times 35~\mathrm{nm}$ with a nanoisland whose long edges measure $20~\mathrm{nm}$ (see Fig. \ref{fig:molecular_systems}).
In all systems, the nanoisland height is fixed at fifteen lattice layers.
Due to computational constraints, the main results presented in the manuscript are obtained using System 1. 
However, the key findings are verified to be independent of system size, as demonstrated in \hyperref[sec:extended]{\edR{Section~S10}}.

The intramolecular interactions in graphene are modeled using the second-generation REBO potential \cite{REBO2002}, while the intermolecular interactions between the different graphene layers and the nanoisland are described using a 12--6 Lennard--Jones (LJ) potential with a cutoff radius of 1.2 nm. 
The LJ potential parameters are: $\sigma_{CC} = 3.40$ \AA\ and $\epsilon_{CC} = 0.00240$ eV, and $\sigma_{CPb} = 3.37$ \AA\ and $\epsilon_{CPb} = 0.01964$ eV. 
The parameters $\sigma_{CC}$ and $\epsilon_{CC}$ are taken from reference \cite{Li2016}, whereas the parameters $\sigma_{CPb}$ and $\epsilon_{CPb}$ are obtained using the combination rules $\sigma_{ij} = (\sigma_{i} + \sigma_{j})/2$ and $\epsilon_{ij} = \sqrt{\epsilon_{i}\epsilon_{j}}$, where $\sigma_{C}$ and $\epsilon_{C}$ are taken from CHARMM - Metal force field \cite{CHARMM2009} and $\sigma_{Pb}$ and $\epsilon_{Pb}$ from reference \cite{Heinz2008}. 
The intramolecular interactions within the Pb nanoisland are modeled using an EAM potential parameterized according to reference \cite{WangPb2018}.

\cleardoublepage

\paragraph{9.	Molecular dynamics protocols.}
\label{sec:protocols}

All simulations were performed using the Large-scale Atomic/Molecular Massively Parallel Simulator (LAMMPS) \cite{LAMMPS2022}. 
In all cases, the graphene substrate, consisting of three layers, was first equilibrated independently. 
Periodic boundary conditions were applied in the $x$ and $y$ directions only.
The atomic positions of the carbon atoms were initially relaxed by minimizing the potential energy using a conjugate gradient algorithm, with energy and force tolerances of $10^{-15}$ eV and $10^{-10}$ eV/\AA, respectively. 
Simultaneously, the simulation box dimensions in the $x$ and $y$ directions were allowed to relax to ensure zero external pressure.
Following this initial relaxation, molecular dynamics simulations were carried out in the $NPT$ ensemble. 
The box lengths in the $x$ and $y$ directions were allowed to fluctuate under zero external pressure using a Nos\'e--Hoover thermostat and barostat, with damping parameters of 0.1 ps and 1 ps for temperature and pressure control, respectively. 
These simulations were performed for 5 ns at a temperature of 5 K, consistent with the experimental conditions, and at zero external pressure. 
A time step of 1 fs was used throughout this stage and all subsequent simulations.
After equilibration in the $NPT$ ensemble, the system was further evolved in the $NVT$ ensemble using a Nos\'e--Hoover thermostat for an additional 5 ns.

Then, the Pb nanoisland is deposited on the substrate. 
After deposition, all subsequent simulations are carried out at constant volume unless otherwise specified. 
The bottom graphene layer is treated as an effective substrate. 
Accordingly, the motion of its carbon atoms is constrained in the $z$ direction, while remaining free in the $x$ and $y$ directions. 
This constraint is implemented using a harmonic potential for each carbon atom of the bottom graphene layer with a stiffness of $100~\mathrm{N/m}$.
To evaluate the energetic contributions as a function of the interfacial angle, the nanoisland is initially placed at a prescribed orientation. 
Throughout the simulation protocol, the nanoisland is allowed to translate, while the torque about its center of mass is removed at every time step to suppress rotation and maintain a fixed interfacial angle.
The simulation protocol proceeds as follows. 
First, the system is relaxed at $5~\mathrm{K}$ for $1~\mathrm{ns}$ using a Langevin thermostat with a damping parameter of $2~\mathrm{ps}$. 
Next, an annealing stage is performed, in which the temperature is increased from $5~\mathrm{K}$ to $200~\mathrm{K}$ over $50~\mathrm{ps}$ and subsequently maintained at $200~\mathrm{K}$ for $200~\mathrm{ps}$. 
This is followed by a quenching stage, where the system is cooled from $200~\mathrm{K}$ back to $5~\mathrm{K}$ over $5~\mathrm{ns}$ using the same Langevin thermostat.
After quenching, the system is equilibrated at $5~\mathrm{K}$ for $0.5~\mathrm{ns}$. 
The thermostat is then removed from all atoms in the nanoisland. 
In the graphene substrate, the thermostat is removed from the two upper layers, while the bottom layer remains coupled to the Langevin thermostat at $5~\mathrm{K}$. 
This final equilibration stage is performed for $2~\mathrm{ns}$.
Finally, production simulations are carried out for $2~\mathrm{ns}$. 
During this stage, the relevant quantities are sampled every $1~\mathrm{ps}$ to compute the energetic contributions. 
The reported energy components in the main text correspond to time-averaged values obtained from these simulations. Because only the bottom layer is thermostatted during production, the kinetic energy left by the preceding stage relaxes slowly, and the potential energy drifts with it, by 0.1--0.2~eV over the 2~ns in some runs. The total energy is therefore corrected for the excess kinetic energy of each run, $E^{*} = \langle E_{\rm p}\rangle - \alpha\,(\langle E_{\rm k}\rangle - \tfrac{3}{2}Nk_{\rm B}T)$, with $\alpha = 0.97$, close to the value of 1 expected for a harmonic solid and to the ratio between the drifts of the two energies within a run (0.94). Within each production run $E^{*}$ stays constant to $\pm$0.02~eV while the potential energy drifts. For System~1, $E^{*}$ is the mean of two consecutive 2~ns windows of the same run, which agree within 5~meV. The energy components are not corrected; the correction changes the total by at most $\approx$0.15~eV, and only through the thermal energy of the run, not through the configuration.
When assessing the role of out-of-plane degrees of freedom, additional simulations are performed in which all carbon atoms in the graphene substrate are constrained along the $z$ direction using a harmonic potential with stiffness $k$. 
This constraint is applied throughout the entire simulation protocol, which is otherwise identical to that described above. The value $k = 0$~N/m denotes the absence of this additional restraint: the bottom graphene layer remains tethered along $z$ at 100~N/m in all simulations, including those labelled unconstrained.

To analyze spontaneous rotation, simulations are initiated from the final configuration obtained using the protocol described above, with the nanoisland initially oriented at $14^\circ$.
In this case, the nanoisland is allowed to rotate freely about its center of mass. 
To prevent spurious drift, the linear momentum of the center of mass is removed throughout the simulation, thereby suppressing any net translation across the substrate.
All atoms in the system evolve freely, with the exception of the bottom graphene layer, whose atoms remain coupled to a Langevin thermostat with a damping parameter of $2~\mathrm{ps}$.
The system is then evolved for $10~\mathrm{ns}$, during which the rotational dynamics of the nanoisland are analyzed.

\cleardoublepage

\paragraph{10.	Energy landscapes for extended systems.}
\label{sec:extended}

\begin{figure}[!t]
\renewcommand{\figurename}{{\bf Figure}}
\includegraphics[width=0.98\columnwidth]{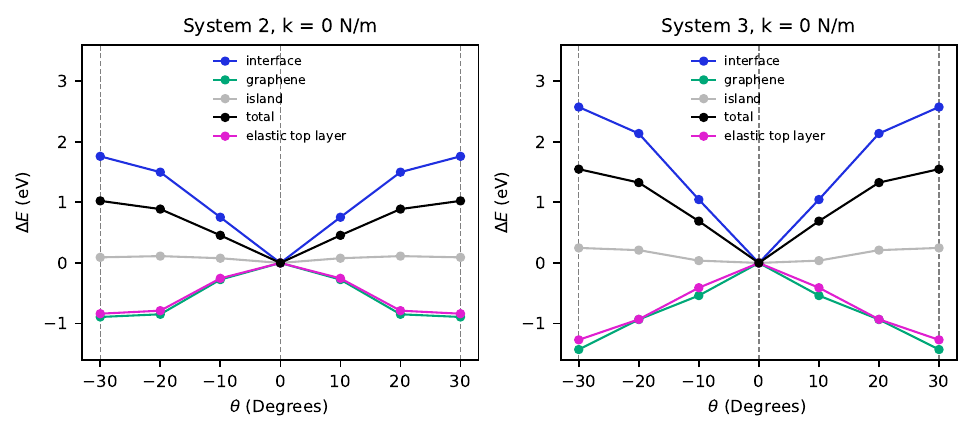}\\
\caption{
\textbf{Energy landscapes for different systems.} 
Potential energy landscapes as a function of nanoisland orientation for System 2 (left) and System 3 (right), with unconstrained graphene ($k = 0$~N/m). 
The total energy (black) is decomposed into its constituent contributions: interfacial potential energy (blue), graphene internal energy (green), elastic strain energy of the top graphene layer (pink), and nanoisland internal energy (gray). 
The total is corrected for the kinetic-energy excess of each run (\edR{Section~S9}); the components are not.
Vertical dashed lines denote the zigzag ($0^{\circ}$) and armchair ($30^{\circ}$) graphene crystallographic directions.
Data for $\theta < 0$ are obtained by symmetry, $E(-\theta) = E(\theta)$.
}
\label{fig:energy_landscapes}
\end{figure}

\begin{figure}[!ht]
\renewcommand{\figurename}{{\bf Figure}}
\centering
\includegraphics[width=0.55\columnwidth]{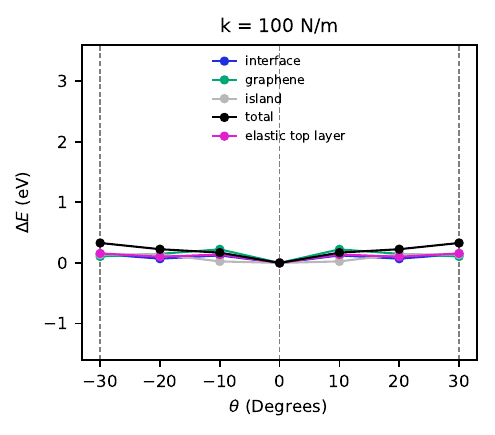}\\
\caption{
\textbf{Flattening of the energy landscape under the out-of-plane constraint.} Same decomposition as in \edR{Fig.~\ref{fig:energy_landscapes}} for System~3 with the $z$ position of every carbon atom restrained by harmonic springs of stiffness $k = 100$~N/m, on the same energy scale. The angular dependence of every contribution nearly vanishes, as for System~1 (\edR{Fig.~3e of the main text}).
}
\label{fig:energy_landscapes_k100}
\end{figure}

\begin{figure}[H]
\renewcommand{\figurename}{{\bf Figure}}
\includegraphics[width=0.84\columnwidth]{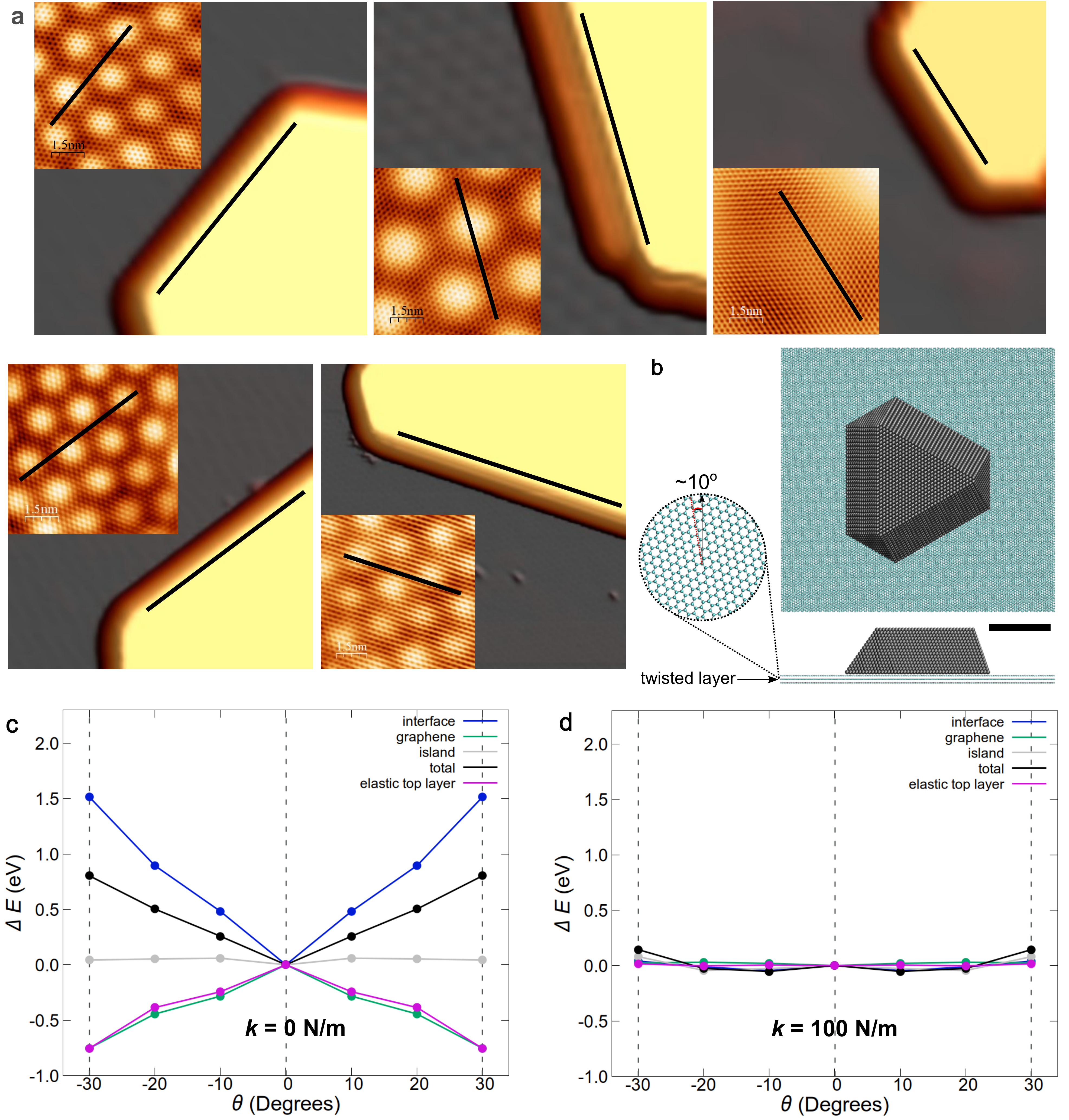}\\
\caption{
\textbf{Alignment on twisted graphene substrates.} 
\textbf{(a)} STM topography images displaying Pb islands on graphene domains with different twist angles between the first and second graphene layers, which form moiré potentials of various periodicities (atomic resolution insets). Solid black lines indicate the orientation of Pb islands and the zigzag direction of the graphene top layer. In every case the islands are locked in the graphene zigzag direction, regardless of the moiré potential's periodicity. Tunneling parameters: $I$=50 pA, $V$=600 mV for all large-scale images and ($I_1$=1.55 nA, $V_1$=280 mV), ($I_2$=81 pA, $V_2$=190 mV), ($I_3$=500 pA, $V_3$=600 mV), ($I_4$=1.16 nA, $V_4$=81 mV), ($I_5$=1.6 nA, $V_5$=450 mV) respectively for the atomic resolution insets (from left-to-right, top-to-bottom).
\textbf{(b)} Atomistic model of the twisted-substrate system, twist angle $\theta \sim$10$^{\circ}$, periodicity of the graphene-graphene moir\'e pattern $P \sim 1.4$ nm. 
Scale bar is 5~nm (applicable to both top and side views); the inset provides a magnified view highlighting the twist angle of the middle graphene layer. 
Potential energy landscapes as a function of interface orientation under \textbf{(c)} unconstrained and \textbf{(d)} out-of-plane restricted conditions. 
Energy contributions are color-coded: total energy (black), interfacial potential energy (blue), graphene internal energy (green), elastic strain energy of the top graphene layer (pink), and Pb island internal energy (gray).
}
\label{fig:moire_graphene}
\end{figure}

Figure \ref{fig:energy_landscapes} displays the potential energy landscapes for Systems 2 and 3 (detailed in \hyperref[sec:model]{\edR{Section~S8}}), which represent larger system sizes than those discussed in the main text, with unconstrained graphene.
As shown, both extended systems reproduce the energy trends observed in the main text. 
When the carbon atoms are free to move out of plane, the energy contributions exhibit a strong orientation dependence. Restricting their out-of-plane motion flattens the energy landscape, as shown for System~3 in \edR{Fig.~\ref{fig:energy_landscapes_k100}} and for System~1 in \edR{Fig.~3e of the main text}.

More specifically, the total and interfacial potential energy exhibits a minimum at the alignment configuration of the island with the zigzag direction, increasing monotonically with angular deviation. For graphene internal energy, it displays a maximum at the aligned configuration and decreases as the system rotates away from it.
As in the main text, the elastic strain energy of the top graphene layer is the dominant factor driving the total energy variation of the substrate.

\looseness=-1
The depth of the well grows in proportion to the contact area. At $30^{\circ}$, the interfacial well is $\approx$ 1.05, 1.76, and 2.58~eV for Systems 1, 2, and 3, with contact areas of 155.8, 263.9, and 395.9~nm$^2$ (\edR{Table~\ref{tab:dynamics}}). The well depth per unit area is therefore nearly constant, $\approx$ 6.7, 6.7, and 6.5~meV/nm$^2$, whereas the contact perimeter grows only by factors of 1.34 and 1.68.  A periodic calculation without edges (\edR{Section~S7}), with the same graphene and C--Pb potentials, gives the same well per unit area, $\approx$7.4~meV/nm$^2$ for a rigid Pb slab. In every system, the interfacial variation is 1.7--1.8 times the total one (corrected as in \edR{Section~S9}), and the elastic energy of the top graphene layer varies by about minus half the interfacial one ($-0.43$ to $-0.49$ times at $30^{\circ}$), as expected for linear elastic relaxation (\hyperref[sec:continuum]{\edR{Section~S16}}). The angular shape also follows the continuum prediction, Eq.~\eqref{eq:S16energy}: using only $q(\theta)$ from the lattice constants, its dominant term (Eq.~1 of the main text) gives $\Delta E(10^{\circ})/\Delta E(30^{\circ}) \approx 0.41$ and $\Delta E(20^{\circ})/\Delta E(30^{\circ}) \approx 0.84$ (0.38 and 0.82 including the foundation stiffness $k_s$ of \edR{Section~S16}), against 0.44 and 0.83 for System~1, 0.43 and 0.85 for System~2, and 0.41 and 0.83 for System~3. A fit of the interfacial well against the contact area gives an exponent of $0.97 \pm 0.01$.

The internal energy of the Pb island varies little with orientation. It rises by at most $\approx$0.1~eV for Systems 1 and 2, and by $\approx$0.25~eV for System 3, with its minimum at the aligned orientation. For System 3 it amounts to about 10\% of the variation of the interfacial energy and favors the same aligned orientation, so the landscape remains governed by the graphene substrate. Its size does not follow the contact area, as a relaxation of the Pb surface would, and in any case it is small and favors the same orientation as the interface.

A related situation has been simulated for Au islands on MoS$_2$~\cite{Trillitzsch2018}, with a rigid substrate and a fully deformable island about twice the size of the largest one considered here (40~nm edges, $\approx$885~nm$^2$ contact). There, the island rotates spontaneously until its edges match the substrate lattice, reaching a sharp minimum of the angular energy. Here, by contrast, the contribution of the island is at most about 10\% of the interfacial variation, and the alignment is governed by the graphene substrate.

\cleardoublepage

\paragraph{11.	Energy landscapes for twisted systems.}
\label{sec:twisted}

The synthesis method we use to obtain the graphene substrate results in a random alignment between adjacent layers (see \hyperref[sec:sample]{\edR{Section~S2}}). 
This structural variation is evidenced by the characteristic moir\'e patterns observed in scanning tunneling microscopy (STM) topographies (Fig. \ref{fig:moire_graphene}). 
To demonstrate the generality and robustness of the mechanism discussed in the main text, which considers a zero-twist configuration, we performed complementary molecular dynamics simulations on a substrate featuring a representative twist angle of $\sim$10$^{\circ}$, corresponding to a moir\'e periodicity $P \sim 1.43$ nm.

The model system was constructed following the computational protocol detailed in reference~\cite{Gao2021}. 
Briefly, the lateral $x-y$ dimensions of the graphene layers were chosen to match the unrolled orthogonal dimensions of a carbon nanotube of equivalent scale to the system analyzed in the main text. 
This is done in order to be able to apply periodic boundary condition in $x$ and $y$ directions. 
The substrate comprises a three-layer graphene stack where, defining the $+y$ direction along the zigzag orientation, the top and bottom layers are oriented at $0^{\circ}$ relative to the $+y$ axis, whereas the middle layer is twisted at an angle of $\sim$10$^{\circ}$ (see Fig. \ref{fig:moire_graphene}). 
To ensure consistency across models, the deposited Pb nanoisland corresponds to System 1, and all subsequent simulation parameters and energy calculations strictly follow the methodology described for the main results (see \hyperref[sec:model]{\edR{Section~S8}}).

Figure \ref{fig:moire_graphene} shows the energy landscapes for the twisted substrate configuration, comparing the fully unconstrained top graphene layer against the out-of-plane restricted condition. 
The energetic trends are consistent with the zero-twist results presented in the main text. 
Specifically, for the case of the out-of-plane restriction, the energy landscapes look flat, meaning independence with respect to the interface configuration.
For the unconstrained case, both the total and interfacial potential energies exhibit a distinct minimum at the zigzag alignment, increasing with angle deviation. 
The primary distinction for the twisted system under consideration is a larger energy difference between $0^{\circ}$ and $30^{\circ}$ for both the total and interfacial energies ($\sim$0.8~eV and $\sim$1.5~eV, respectively) compared to the untwisted baseline ($\sim$0.5~eV and $\sim$1.0~eV, respectively; total energies without the kinetic-energy correction of \hyperref[sec:protocols]{\edR{Section~S9}}). This difference rests mainly on the $30^{\circ}$ point; at $10^{\circ}$ and $20^{\circ}$ the interfacial energy is close to that of the untwisted case (0.48 and 0.90~eV above its value at $0^{\circ}$, against 0.46 and 0.87~eV).  
Conversely, the graphene internal energy reaches its maximum at the zigzag orientation and decreases upon rotation. 
Similar as for the untwisted case, the elastic strain energy of the top graphene layer remains the dominant factor driving the internal energy variation of the substrate. 
This dominant elastic contribution elucidates why the underlying mechanism is robust against variations in the twist angle, aligning well with experimental observations.

\cleardoublepage

\paragraph{12.	Out-of-plane displacements in graphene structures under different alignments.}
\label{sec:outofplane}

\begin{figure}[!htp]
\renewcommand{\figurename}{{\bf Figure}}
\includegraphics[width=0.98\columnwidth]{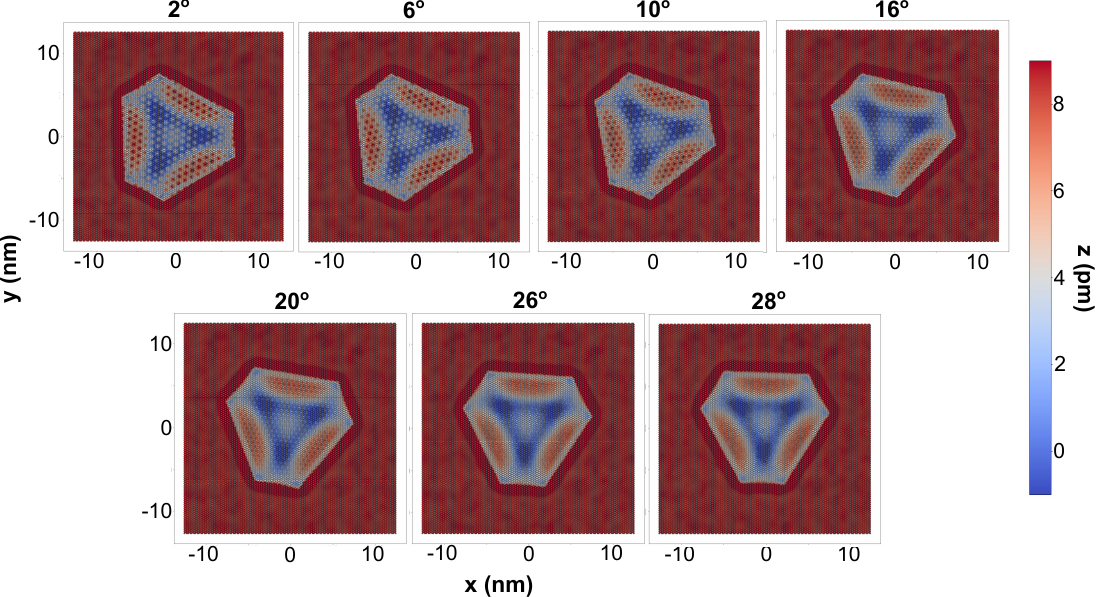}\\
\caption{
\textbf{Out-of-plane deformation for different angles.} 
Maps of the $z$-coordinates of the carbon atoms in the graphene layer in direct contact with the nanoisland, shown for different orientations of the latter.
}
\label{fig:out-of-plane_deformation}
\end{figure}

Figure \ref{fig:out-of-plane_deformation} shows representative examples of maps of the $z$-coordinates of the carbon atoms in the graphene layer in direct contact with the nanoisland for different island orientations. 
An orientation of $0^{\circ}$ corresponds to the island edges aligned with the zigzag direction, while $30^\circ$ corresponds to alignment with the armchair direction.
As seen, the out-of-plane corrugation accompanied with the undulation of the graphene layer is most evident for configurations close to equilibrium and progressively decreases as the island orientation deviates from this configuration. 
For angles larger than $20^\circ$, although the deformation induced by the nanoisland remains, the corrugation with the undulation in the $z$-coordinates becomes essentially negligible.
This out-of-plane corrugation carries an energetic cost, as shown in \edR{Fig.~3 of the main text}, and controls the potential energy landscape at the graphene/Pb(111) interface (see the main text for discussion).

\cleardoublepage

\paragraph{13.	Force and torque: atoms in the lower layer of the Pb nanoisland.}
\label{sec:force}

\begin{figure}[!t]
\renewcommand{\figurename}{{\bf Figure }}
\includegraphics[width=0.90\columnwidth]{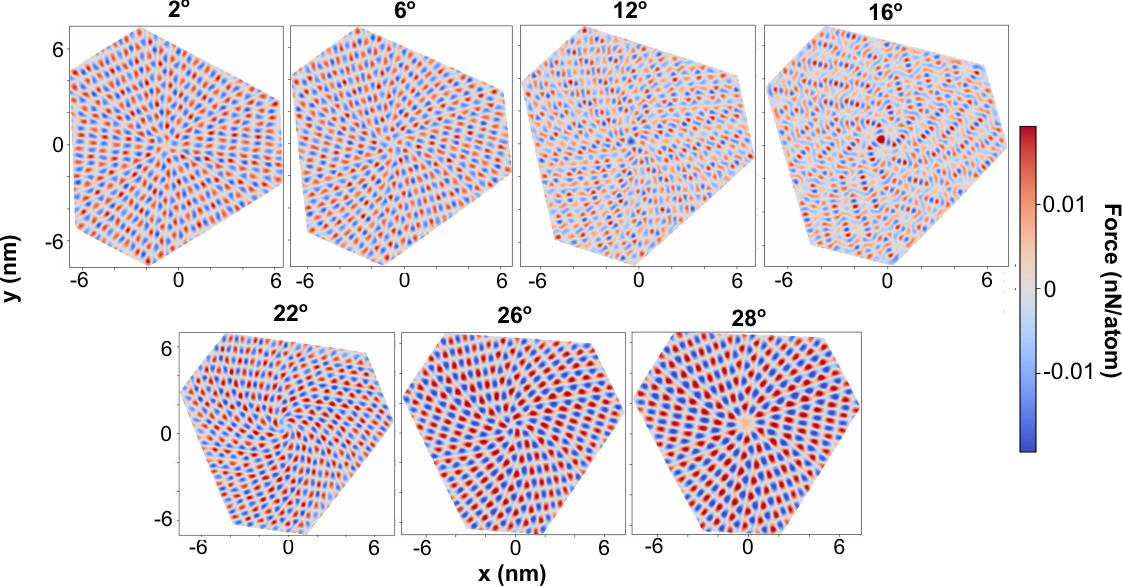}\\
\caption{
\textbf{Force per atom.} 
Maps of the tangential force per atom for different configurations, calculated from the substrate-induced force on each Pb atom in the bottom layer of the nanoisland.
}
\label{fig:force_per_atom}
\vspace{4mm}
\includegraphics[width=0.90\columnwidth]{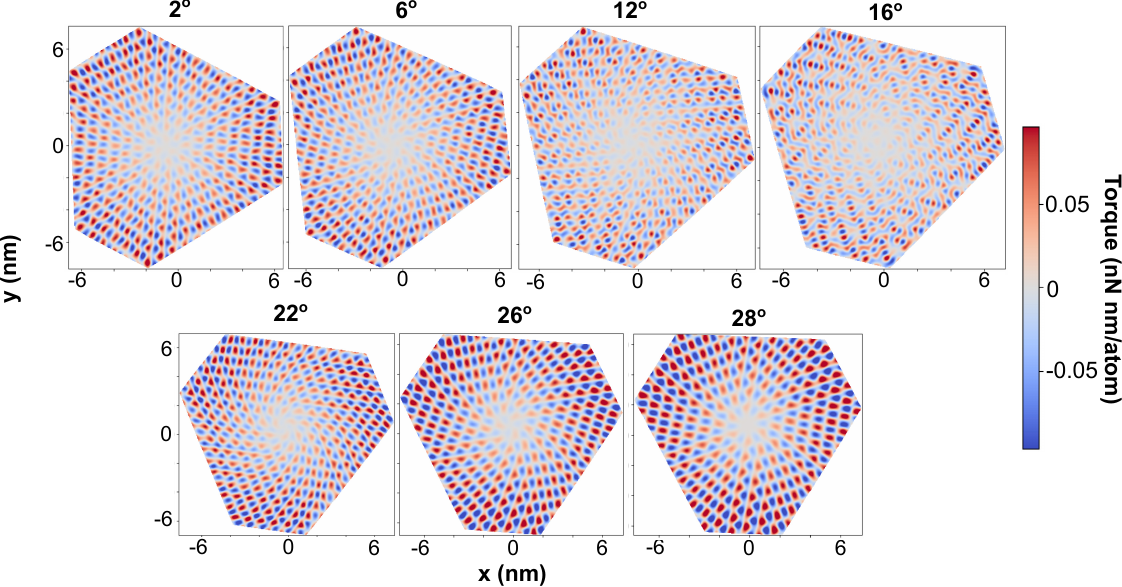}\\
\caption{
\textbf{Torque per atom.} 
Maps of the torque per atom for different configurations, calculated from the substrate-induced force on each Pb atom in the bottom layer of the nanoisland.
}
\label{fig:torque_per_atom}
\end{figure}

\begin{figure}[!ht]
\renewcommand{\figurename}{{\bf Figure}}
\includegraphics[width=0.98\columnwidth]{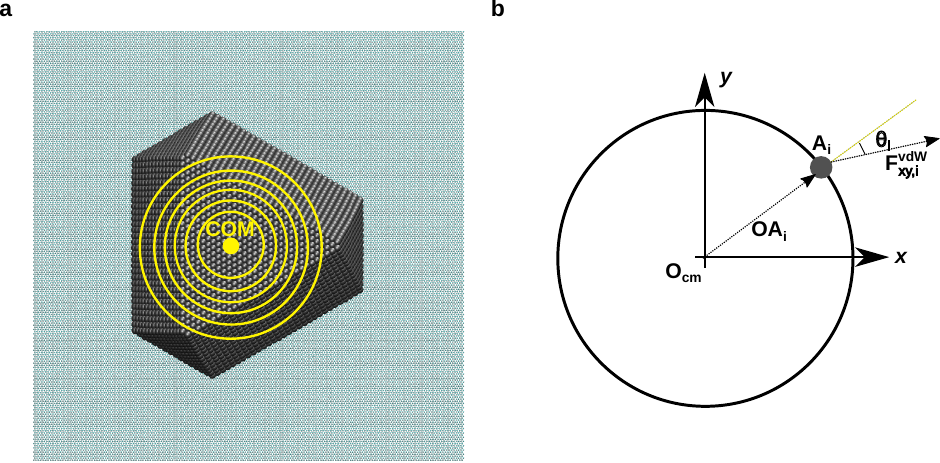}\\
\caption{
\textbf{Calculation of torque vs radius.} 
\textbf{(a)} Schematic representation of the concentric shells used to compute the tangential force and torque arising from the interaction with graphene.
Each shell is 4 \AA\
wide.
\textbf{(b)} Geometrical representation of the vectors involved in the calculation. 
$\mathbf{O}_{\mathrm{cm}}$ denotes the projection of the center of mass of the island onto the $x$–$y$ plane, $\mathbf{A}_i$ is the position vector of the $i$-th Pb atom, and $\mathbf{F}^{\mathrm{vdW}}_{xy,i}$ corresponds to the in-plane components of the interaction force between the island and the substrate. 
The vector $\mathbf{O}_{\mathrm{cm}}\mathbf{A}_i$ connects the center of mass to the $i$-th atom, and $\theta_i$ is the angle between $\mathbf{O}\mathbf{A}_i$ and $\mathbf{F}^{\mathrm{vdW}}_{xy,i}$.
}
\label{fig:torque_v_radius}
\end{figure}

Figure \ref{fig:force_per_atom} shows representative examples of spatial maps of the tangential force per atom, computed for the Pb atoms in the bottom layer of the nanoisland, i.e., those in direct contact with the graphene substrate. 
The tangential force is evaluated as follows. 
We first determine the time-averaged atomic positions obtained during the production stage of the simulation. 
Using these positions, we compute the total force acting on the $i$-th Pb atom arising from its interaction with the substrate (van der Waals interactions). 
This force is then projected onto the $x$–$y$ plane, and its tangential component is extracted as the component perpendicular to the radial vector connecting the projected center of mass of the island in $x-y$ to the position of the $i$-th Pb atom (see Fig.\ref{fig:torque_v_radius}b in \hyperref[sec:torque]{\edR{Section~S14}}). 
A positive sign is assigned to forces inducing clockwise rotation.
For visualization purposes, all force maps are smoothed using a Gaussian filter.

The maps reveal well-defined geometric patterns in the distribution of the tangential force, with clear cancellations at fixed radial distances (i.e., comparable numbers of positive and negative contributions at a given radius), reflecting the underlying symmetry of the system. 
This symmetry is locally broken at the boundary of the nanoisland, most strongly at its vertices, where the local force is largest (\hyperref[sec:torque]{\edR{Sections~S14}} and \hyperref[sec:continuum]{S16}). 
As the system is rotated away from the equilibrium configuration, the tangential force patterns evolve into spiral-like structures, indicative of a chiral distribution and a preferred direction of rotation. 
As the orientation approaches the unstable equilibrium at $30^{\circ}$, these spiral features progressively vanish, and the force distribution recovers a symmetric pattern similar to that observed near equilibrium.

Figure \ref{fig:torque_per_atom} shows representative examples of maps of the torque per atom associated with the tangential component of the force arising from the interaction with the substrate. 
The calculation follows the same procedure described for the tangential force, with the additional step that the force acting on the $i$-th Pb atom is multiplied by its radial distance from the center of mass of the island in the $x$–$y$ plane.
The resulting spatial patterns closely resemble those obtained for the tangential force. 
The main difference is that the intensity of the maps increases with radial distance, resulting in enhanced contrast toward the edges of the nanoisland, where the local compensation is incomplete.

\cleardoublepage

\paragraph{14.	Calculation of torque as a function of radial distance.}
\label{sec:torque}

The torque as a function of radial distance is computed using the following procedure.
We first determine the time-averaged atomic positions obtained during the production stage of the simulation. 
Using these positions, the center of mass of the nanoisland is determined and projected onto the $x$–$y$ plane. 
The island is then divided into concentric circular shells in this plane (see Fig.\ref{fig:torque_v_radius}b), each with a thickness of $dr = 4\,$\AA, comparable to the lattice constant of Pb. 
For each shell, all atoms belonging to the island within the corresponding radial interval—integrated along the $z$ direction—are included in the torque calculation.
To compute the torque associated with shell $n$, located at a radial distance $r = n dr$, we consider all Pb atoms within that shell and evaluate the force acting on each atom due to its interaction with the substrate (van der Waals interactions). 
The total force on the $i$-th atom is projected onto the $x$–$y$ plane, $\textbf{F}^{vdW}_{xy,i}$, and its tangential component is obtained by projecting onto the direction perpendicular to the radial vector connecting the center of mass of the island to the position of the $i$-th atom (see Fig. \ref{fig:torque_v_radius}b).
The tangential force acting on the $i$-th atom is then given by:
\begin{equation}
    F^i_t = |\textbf{F}^{vdW}_{xy,i}|\sin\theta_i,
\end{equation}
where $\theta_i$ is the angle between the radial vector connecting the island center of mass to the $i$-th Pb atom and the vector $\mathbf{F}^{\mathrm{vdW}}_{xy,i}$.
The average tangential force per atom in shell $n$ is defined as:
\begin{equation}
    F^{\rm shell,n}_t = \dfrac{1}{N} \sum_{i=1}^N F^i_t
\end{equation}
with $N$ the total number of Pb atoms in the shell. 
We adopt the convention of a positive tangential force when it points in the clockwise direction. 
The corresponding torque for that shell is obtained as follows:
\begin{equation}
    \tau^{\rm shell,n}_t = R_{\rm shell,n}F^{\rm shell,n}_t 
\end{equation}
with $R_{\rm shell,n} = n dr$.

Because the shell value is an average over the atoms of the shell, $\tau^{\rm shell,n}_t$ is a torque per atom. It shows where the local torque is largest, but not where the net torque comes from. The net torque is the slope of the total energy profile (black line in \edR{Fig.~3b of the main text}), which depends on the angle. For System~1 this slope is about 1.1~eV/rad on average between $0^{\circ}$ and $30^{\circ}$, and the corrected profile rises nearly linearly from $0^{\circ}$, with about 1~eV/rad already over the first $2^{\circ}$. For System~1, with $\approx$1500 Pb atoms in contact (155.8~nm$^2$ at 0.106~nm$^2$ per atom), 1~eV/rad amounts to $\approx$$1\times10^{-4}$~nN\,nm per contact atom, hundreds of times smaller than the per-atom values at the boundary in \edR{Fig.~4d of the main text}. It is therefore a small residual of large, mostly compensating local contributions.

\cleardoublepage

\paragraph{15.	Damped harmonic oscillator behavior.}
\label{sec:damped}

\begin{figure}[!ht]
\renewcommand{\figurename}{{\bf Figure }}
\includegraphics[width=0.98\columnwidth]{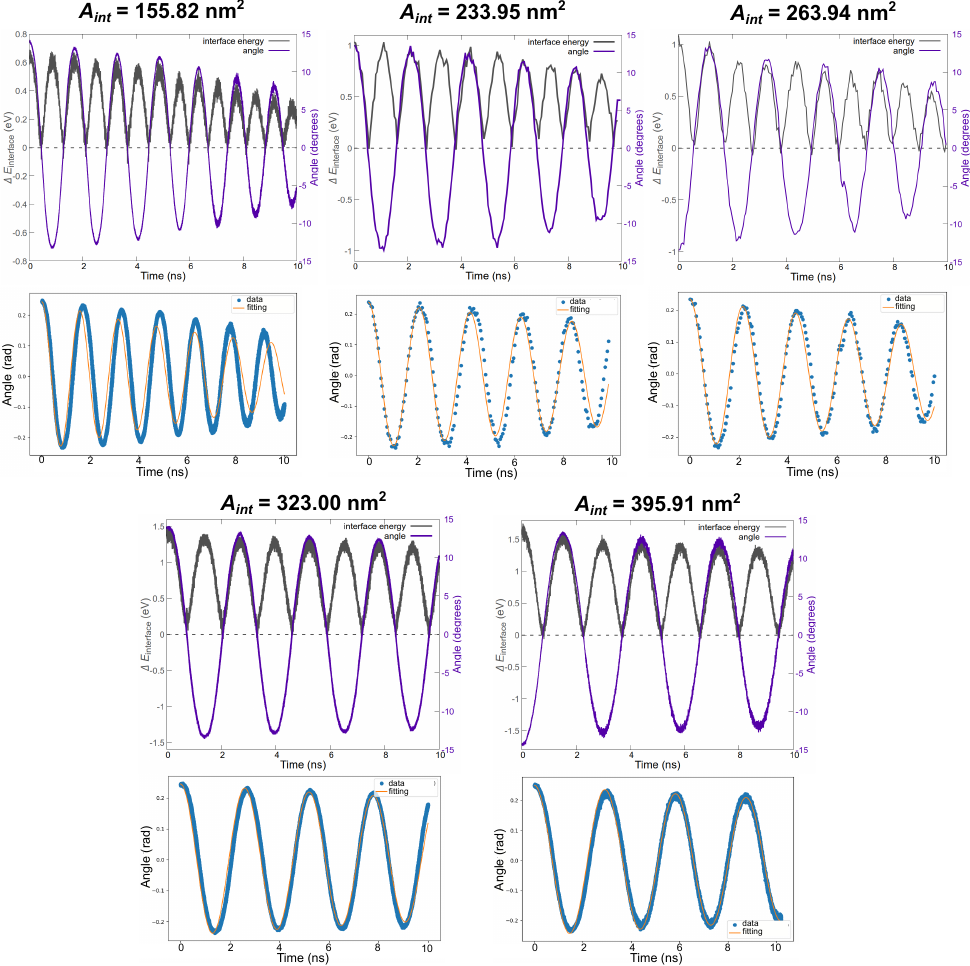}\\
\caption{
\textbf{Damped harmonic oscillator.} 
Representative examples of the time evolution of the interfacial potential energy and orientation dynamics for nanoislands of varying sizes. 
\textit{Top panels:} Interfacial energy (left $y$-axis, gray) and orientation angle relative to the graphene zigzag direction (right $y$-axis, purple) as a function of time for configurations characterized by their respective interfacial contact areas under a constant nanoisland height. 
\textit{Bottom panels:} Time evolution of the orientation angle plotted alongside the corresponding analytical fit obtained from the analytical model.
}
\label{fig:damp-osc}
\end{figure}

Figure \ref{fig:damp-osc} shows representative plots of the time evolution of both the interfacial potential energy and the orientation angle between the edges of the nanoisland and the zigzag direction of the graphene substrate across the different configurations. 
Specifically, in addition to the systems detailed in \hyperref[sec:model]{\edR{Section~S8}}, two expanded systems were investigated under identical specifications--namely, a three-layer graphene substrate hosting a truncated octahedral nanoisland with a constant vertical height regardless of its lateral dimensions. 
These additional tests consider nanoislands with long edges of $\sim 12.5$~nm and $\sim 17.5$~nm, supported by graphene sheets with lateral dimensions of $\sim 27.5$~nm and $\sim 31$~nm, respectively.
For each size, we ran five trajectories and their average is the one presented in Figure 4e in the main text (four for the 17.5~nm island; see below). The 12.5~nm island has longer short edges than the others (\edR{Section~S8}); without it the exponents given below do not change ($I \propto A^{2.28}$, $n = -0.655$, $K \propto A^{0.97 \pm 0.07}$).
The specific simulation protocol is also described in \hyperref[sec:protocols]{\edR{Section~S9}}.

For all cases, both the interfacial energy and the orientation angle exhibit a clear damped oscillatory behavior, characterized by a progressive decrease in amplitude over time. 
This decay reflects the dissipation of energy into the substrate due to interfacial friction between the nanoisland and graphene.
This dynamical behavior can be quantitatively described by an underdamped harmonic oscillator, governed by the following differential equation and its corresponding analytical solution:
\begin{equation}
    \label{eq:damp-osc}
    \dfrac{d^2\theta}{dt^2} + \dfrac{2}{\tau}\dfrac{d\theta}{dt} + \omega_0^2 \theta = 0 \quad \Longrightarrow \quad \theta (t) = \theta_0 e^{-t/\tau} \cos \left( \omega_d t + \phi \right) \quad {\rm with} \quad \omega_d^2 = \omega_0^2 - \dfrac{1}{\tau^2}.
\end{equation}
$\omega_0$ is the natural frequency of the undamped system, and $\tau$ is the characteristic decay time of the oscillation amplitude, whose envelope follows $e^{-t/\tau}$. 
Consequently, the angle decays as $\theta \propto e^{-t/\tau}$, and the interfacial energy, which is quadratic in $\theta$ near the minimum, oscillates at twice the frequency and decays as $E \propto e^{-2t/\tau}$.

To extract the dynamical parameters $\omega_d$ and $\tau$, we fitted the time evolution of the orientation angle to the analytical solution of an underdamped harmonic oscillator. The five trajectories of each size differ only in the random seed of the Langevin thermostat and in the equilibrated configuration from which they start, so the initial angle varies between $13.4^{\circ}$ and $14.4^{\circ}$. Two trajectories of the 17.5~nm island share the seed; only one of them is used, so that size is averaged over four trajectories. All trajectories cover 10~ns, except one of the 12.5~nm island, which ended at 6.5~ns. 
The initial amplitude $\theta_0$ was fixed to the initial angle of the system and the phase $\phi$ to zero. Leaving $\theta_0$, $\phi$ and an angular offset free changes $f$ by 1--2\%. Fitted over successive thirds of the trajectory, $f$ rises by about 10\% as the amplitude decays, reflecting the anharmonicity of the well at $14^{\circ}$; the reported frequencies therefore characterize the relaxation from this amplitude.
The fitting was carried out using a nonlinear least-squares procedure based on the Levenberg–Marquardt algorithm, as implemented in the \texttt{scipy.optimize.curve\_fit} routine. 
The model function we use for $\theta(t)$ is the one defined in equation \ref{eq:damp-osc}.
The optimal values of $\tau$ and $\omega_d$ were obtained by minimizing the squared deviation between the model and the simulation data. 
The quality of the fit was assessed by direct comparison between the fitted curve and the numerical results, confirming an accurate description of both the oscillatory behavior and the exponential decay (see \edR{Fig.~\ref{fig:damp-osc}} for some examples).
The resulting frequencies $f = \omega_d/2\pi$ are listed in \edR{Table~\ref{tab:dynamics}}, together with $I$ and $K/A$ (see below). A fit of $f \propto A^{n}$ gives $n = -0.65 \pm 0.03$. The decay times are less well defined. Over the 10~ns of each trajectory the amplitude falls by only 10--35\%, so $\tau$ is an extrapolation that varies widely among trajectories of the same island, and we do not report it. The 10~ns trajectories span between three and six oscillation periods. Longer trajectories would be needed to determine $\tau$, and its size dependence, reliably.

\begin{table}[H]
\caption{Moment of inertia $I$, oscillation frequency $f$, and angular stiffness per unit area $K/A$ of the rotational relaxation for the five island sizes. $A$ is the interfacial contact area and $I$ the moment of inertia about the vertical axis through the center of mass, computed from the relaxed coordinates. $f$ is the mean $\pm$ standard deviation over five trajectories per size (four for the 17.5~nm island), and $K = (2\pi f)^{2} I$.}
\label{tab:dynamics}
\begin{tabular}{ccccc}
\hline
Long edge (nm) & $A$ (nm$^2$) & $I$ ($10^{-37}$~kg\,m$^2$) & $f$ (GHz) & $K/A$ (meV\,nm$^{-2}$\,rad$^{-2}$) \\
\hline
10 & 155.8 & 0.98 & $0.638 \pm 0.017$ & 63.0 \\
12.5 & 234.0 & 2.50 & $0.481 \pm 0.009$ & 60.9 \\
15 & 263.9 & 3.36 & $0.460 \pm 0.008$ & 66.1 \\
17.5 & 323.0 & 5.18 & $0.389 \pm 0.008$ & 59.8 \\
20 & 395.9 & 8.22 & $0.350 \pm 0.005$ & 62.5 \\
\hline
\end{tabular}
\end{table}

\textit{Reference scalings of the frequency with contact area.}
For small oscillations of a rigid island, $\omega_0 = \sqrt{K/I}$, where $K = -dT/d\theta$ is the angular stiffness, $T$ the restoring torque, and $I$ the moment of inertia about the vertical axis through the center of mass.
The five simulated islands have the same height (4~nm) but are not geometrically similar, so we compute $I$ from the atomic coordinates: it grows as $I \propto A^{2.28 \pm 0.02}$, rather than as $A^{2}$.
The angular stiffness is the curvature of the aligning energy, $K = d^{2}E/d\theta^{2}$, so its size scaling follows that of the energy.
If the aligning energy is an energy density over the contact, as in Eq.~\eqref{eq:S16energy}, then $E \propto A$, so $K \propto A$ and $f \propto A^{-0.64}$.
If it is localized at the contact boundary, $E$ grows with the perimeter, as $A^{1/2}$, so $K \propto A^{1/2}$ and $f \propto A^{-0.89}$.

The fit returns the damped frequency $\omega_d$, whereas the scalings above refer to the natural frequency $\omega_0$ (Eq.~\eqref{eq:damp-osc}). Since the damping is weak ($1/\tau^{2} \ll \omega_0^{2}$), the two coincide here. The measured exponent, $n = -0.65 \pm 0.03$, agrees with the value expected for an energy proportional to the contact area and is far from that of a boundary-localized energy. Equivalently, the angular stiffness $K = (2\pi f)^{2} I$ grows as $A^{0.98 \pm 0.06}$, with $K/A = 62.5 \pm 2.2$~meV\,nm$^{-2}$\,rad$^{-2}$ (between 60 and 66 for the five islands). Because the frequency rises as the oscillation decays, $n$ depends slightly on the amplitude at which it is evaluated: windows of fixed amplitude, $12^{\circ}$ and $14^{\circ}$, give $-0.64$ and $-0.59$, while the fit to the whole trajectory, which averages over amplitudes around $12^{\circ}$, gives $-0.65$. The exponent of the stiffness is the more robust test: the static stiffness from the corrected total energy, $K = 2\Delta E(10^{\circ})/\theta^{2}$, grows as $A^{1.09}$ for Systems 1--3, close to the area scaling and far from the boundary one ($A^{1/2}$). The static profile also reproduces the frequencies themselves once its anharmonicity is taken into account: integrating the period of a rigid rotor in the corrected total energy $E^{*}(\theta)$ of System~1 (\edR{Fig.~3b of the main text}), with $I$ from Table~\ref{tab:dynamics}, gives 0.64 and 0.59~GHz for amplitudes of $12^{\circ}$ and $13^{\circ}$, against $0.638 \pm 0.017$~GHz in the molecular dynamics simulations. Because the profile rises almost linearly from $0^{\circ}$, the frequency falls with amplitude, and $K/A$ in Table~\ref{tab:dynamics} is an effective stiffness at the amplitude of the oscillation, smaller than the curvature of the profile near $0^{\circ}$. The dynamics thus confirm that the aligning energy is proportional to the contact area. The static well depths of \hyperref[sec:extended]{\edR{Section~S10}} show the same independently: they grow as $A^{0.97 \pm 0.01}$.

\textit{Note on the decay times.}
The decay times should be taken as indicative rather than as intrinsic properties of the island--graphene contact. In our simulations, the only explicit energy sink is the Langevin thermostat acting on the bottom graphene layer (damping time 2~ps); the finite periodic cell returns substrate phonons to the contact instead of letting them escape; and classical MD omits electronic friction, which may contribute for a metallic island. The weak damping found here therefore indicates that rotational friction is small, but its absolute value, and hence $\tau$, may differ in the experiment.

\textit{Bound on the rotational friction from the experiment.}
Islands pushed across a grain boundary into a domain rotated by up to $30^{\circ}$ are found within $1^{\circ}$ of the new zigzag direction in the first image after the tip is retracted (\hyperref[sec:manipulation]{\edR{Section~S4}} and \edR{Fig.~2 of the main text}). Static rotational friction would arrest an island at the angle $\theta_{\rm res}$ at which the restoring torque equals the maximum friction torque. For a contact of effective radius $R = (A/\pi)^{1/2}$ with a mean friction stress $\tau_f$, the maximum friction torque is that of a disk, $\frac{2}{3}\pi R^{3}\tau_f$, while near $0^{\circ}$ the restoring torque is $\pi R^{2}\varepsilon''(0)\,\theta$, with $\varepsilon''(0)$ the curvature of the aligning energy per unit area. Alignment within $\theta_{\rm res}$ therefore requires
\begin{equation}
\tau_f \lesssim \frac{3}{2}\,\frac{\varepsilon''(0)\,\theta_{\rm res}}{R}.
\label{eq:friction_bound}
\end{equation}
The bound does not depend on how the island rotates during the push, and it becomes stricter for larger islands, because the friction torque grows as $R^{3}$ and the restoring torque as $R^{2}$. If friction is concentrated at the boundary of the contact, as in superlubric contacts, $\tau_f$ is the mean stress over the contact. Thermal activation cannot help the island at 4.5~K, where $k_BT \approx 0.4$~meV is negligible against the aligning energy. For $\varepsilon''(0)$ we use the corrected total energy of System~1 (\edR{Fig.~3b of the main text} and \edR{Section~S9}). It rises nearly linearly from $0^{\circ}$, with $\Delta E(2^{\circ}) \approx 0.035$--0.039~eV, so over the first $2^{\circ}$ the curvature is $\varepsilon''(0) \approx 0.37$--0.41~eV\,nm$^{-2}$\,rad$^{-2}$, larger than a parabolic fit up to $10^{\circ}$ (0.12~eV\,nm$^{-2}$\,rad$^{-2}$) or the dynamics ($K/A \approx 0.063$~eV\,nm$^{-2}$\,rad$^{-2}$, \edR{Table~\ref{tab:dynamics}}, which samples a $14^{\circ}$ amplitude). We take the largest value, which gives the least strict bound. In the 20 crossings, with islands of 47--132~nm, the misalignment in the first image with the island entirely in the new domain is $0^{\circ}$ in 16 cases and $1^{\circ}$ in four; angles are read in integer degrees with a repeatability of $0.39^{\circ}$ (\edR{Section~S5}). The bound applies to islands lying within one domain; islands caught at a grain boundary in an intermediate orientation (\edR{Section~S5}) are held by the boundary and are not included. For the 60~nm island of \edR{Fig.~\ref{fig:GBmanip}} (top facet $\approx$2000~nm$^2$, $R \approx 25$~nm), realigned to $0^{\circ}$ after each of its three crossings, Eq.~\eqref{eq:friction_bound} gives $\tau_f \lesssim 35$~kPa for $\theta_{\rm res} = 0.5^{\circ}$ and $\tau_f \lesssim 70$~kPa for $\theta_{\rm res} = 1^{\circ}$. For the largest island (131.5~nm), the area of its top facet, $\approx$11\,000~nm$^2$, a lower bound on the contact area, gives $R \approx 59$~nm; realigned to $0^{\circ}$, it gives $\tau_f \lesssim 15$ and 30~kPa. We quote this interval, $\tau_f \lesssim 15$--30~kPa: the island is found at $0^{\circ}$, so its misalignment is at most about half a degree, and $1^{\circ}$ is a conservative choice. \edR{Table~\ref{tab:friction}} compares it with the friction stresses of related contacts.

\begin{table}[H]
\caption{Friction stress of the rotation of Pb islands on graphene (upper bound, this work) compared with related contacts.}
\label{tab:friction}
\begin{tabular}{llll}
\hline
System & Motion & Friction stress & Ref. \\
\hline
Pb islands on graphene, 4.5~K & rotation & $\lesssim 15\text{--}30$~kPa (bound) & this work \\
Sb nanoparticles on graphite, frictional & translation & $1.04 \pm 0.06$~MPa & \cite{Dietzel2008} \\
Commensurate graphite mesas & twist & $\approx 2.5$~MPa$^{a}$ & \cite{Shao2026} \\
h-BN on graphite mesas & twist & $\approx 0.13$~MPa$^{a}$ & \cite{Shao2026} \\
Superlubric Sb and Au on graphite & translation & $\lesssim 0.05$~MPa & \cite{Dietzel2013} \\
\hline
\end{tabular}

\raggedright{\footnotesize $^{a}$ From the reported peak torque per unit contact area, 3.32 and 0.17~N/m, as the mean stress of a disk, $3T/(2AR)$, for $R \approx 2~\mu$m.}
\end{table}

\noindent The bound is 35 to 70 times below the friction stress of frictional metal nanoparticles on graphite, 80 to 170 times below that of commensurate contacts under twist, and within the range of structural superlubricity. The comparison with the twisted mesas should be taken with care, because their contacts are a hundred times larger and the mean stress of superlubric contacts decreases with size.

\cleardoublepage

\paragraph{16.	Continuum model of the flexure-mediated torque.}
\label{sec:continuum}

To understand how out-of-plane substrate compliance drives in-plane macroscopic rotation, we model the top graphene layer as a continuous thin elastic plate.
The interaction between the rigid Pb nanoisland and the graphene sheet is defined by an interfacial potential energy per unit area, $V(\mathbf{r}, z)$, where $\mathbf{r}$ is the in-plane coordinate and $z$ is the local vertical separation.
Because the two interacting lattices are incommensurate, their local atomic registry varies periodically across the interface, generating a moir\'{e} pattern.
We separate this potential into a laterally uniform adhesion term, $V_0(z)$, and a periodic corrugation term, $V_{\rm corr}(\mathbf{r}, z)$.
Expanding the corrugation as a Fourier series over the moir\'{e} harmonics yields
\begin{equation}
V(\mathbf{r}, z) \approx V_0(z) + V_1(z) \sum_{m} \cos(\mathbf{q}_m \cdot \mathbf{r}),
\label{eq:S16potential}
\end{equation}
This defines a 2D potential with a periodicity $L(\theta) = a_{\rm Pb} a_{\rm Gr} / (a_{\rm Pb}^2 + a_{\rm Gr}^2 - 2a_{\rm Pb}a_{\rm Gr}\cos\theta)^{1/2}$, governed by the lattice mismatch between the adsorbate ($a_{\rm Pb} =$ 3.45~\AA{} in the contact layer of the simulated islands, against 3.50~\AA{} in bulk Pb) and the substrate ($a_{\rm Gr} = 2.46$~\AA) at an angle $\theta$.
The wavevectors $\mathbf{q}_m$ point along the three symmetry-equivalent directions of the moir\'{e} superlattice and share the magnitude $q = |\mathbf{G}_{\rm Gr} - \mathbf{G}_{\rm Pb}|$, where $\mathbf{G}_{\rm Pb}$ is the vector of the first Pb star closest to $\mathbf{G}_{\rm Gr}$. The six vectors of that star lie at angles $\theta + 60^{\circ}n$ from $\mathbf{G}_{\rm Gr}$, so $q(\theta) = \min_n q_0(\theta + 60^{\circ}n)$, with $q_0(\phi) = |\mathbf{G}_{\rm Gr}|\,(1 + \rho^{2} - 2\rho\cos\phi)^{1/2}$ and $\rho = a_{\rm Gr}/a_{\rm Pb}$. Taking the shortest wavevector gives $q(\theta)$, and the energy below, the $60^{\circ}$ periodicity and the mirror symmetry of the interface: between $0^{\circ}$ and $30^{\circ}$, $q$ grows monotonically, so the energy has its minimum at $0^{\circ}$ and its maximum at $30^{\circ}$.
In terms of this wavevector the moir\'{e} lattice constant is $L = 4\pi/(\sqrt{3}\,q)$, so that $q \approx 0.85$~\AA$^{-1}$ and $L \approx 8.5$~\AA{} at $\theta = 0^{\circ}$ for the relaxed lattices (8.3~\AA{} with the bulk value).
The Novaco--McTague construction of \hyperref[sec:nm]{\edR{Section~S7}} pairs $\mathbf{G}$ with the second Pb star instead, because that pair gives the smallest mismatch near the armchair orientation.
Here we keep the first stars, which give the smallest $q$ near zero twist and reproduce the periods of the simulated corrugation maps at all angles (main text). Near $30^{\circ}$ the second-star pairing would give a longer moir\'e, of $\approx$11.3~\AA, which Eq.~\eqref{eq:S16energy} would favor if its amplitude were comparable. The simulations show that it is not: at $30^{\circ}$ the corrugation has the first-star period, $4.6 \pm 0.5$~\AA, with no component at 11.3~\AA. In the continuum model, the second-star coupling is about 6\% of the first-star one, so its contribution to the well is about 1\%. The Fourier amplitude of the simulated sheet at that period, $\approx$0.2~pm, is no larger at $30^{\circ}$ than at $0^{\circ}$. 
We truncate the expansion at the first harmonic because higher-order lateral modulations of wavevector $Q$ are exponentially suppressed by a decay factor $e^{-Q z}$ extending away from the interface.
At the equilibrium separation $h \simeq 3.5$~\AA, the leading harmonic carries the majority of the physical coupling.
Physically, this potential reflects the atomic stacking enforced by the moir\'{e} lattice mismatch as depicted in \edR{Fig.~\ref{fig:pb-gr_incomm}a}.
It reaches a local minimum (maximum binding) where the Pb and graphene lattices are favorably stacked, and a local maximum where they are unfavorably out of registry (for instance when a Pb atom is on-top of a graphene carbon atom).

This interaction potential drives the out-of-plane moir\'{e} corrugation of the graphene, $w(\mathbf{r})$, depicted in \edR{Figure~3c of the main text}.
We take $w > 0$ when the sheet moves up, toward the island, as in the height maps of \edR{Fig.~3c of the main text}, so that the local separation between island and sheet is $z = h - w$.
We treat the top graphene layer as a continuous thin elastic plate with a bending stiffness of $\kappa = 1.4$~eV, the value of the second-generation REBO potential used in the simulations, including its dihedral term \cite{Lu2009,Lebedeva2019}. 
This continuum description is justified because the moir\'{e} period ($8.5$~\AA) is significantly larger than the graphene lattice constant ($2.46$~\AA), ensuring that the deformation varies slowly on the atomic scale.
The measured corrugation amplitudes, just a few picometers over these wavelengths, correspond to slopes of order $10^{-2}$ at most.
This means that the mechanical response is in the linear regime, where coupling to in-plane strain is negligible.

\begingroup
\textit{Energy of the sheet.}
The energy of the sheet in contact with the island is the sum of its bending energy, the elastic energy of its coupling to the layers beneath, and its interaction with the island at the local separation,
\begin{equation}
E[w] = \int_A \left[ \frac{\kappa}{2} \left(\nabla^{2} w\right)^{2} + \frac{k_f}{2A_{\rm at}}\, w^{2} + V(\mathbf{r}, h - w) \right] dA,
\label{eq:S16functional}
\end{equation}
where $k_f \approx 2.5$~N/m is the stiffness, per carbon atom, of the coupling to the layers beneath (computed from the interlayer Lennard--Jones parameters of \hyperref[sec:model]{\edR{Section~S8}}; $k_f = 48\pi\,\epsilon_{CC}\, n_C \approx 2.2$~N/m in the continuum limit at the free interlayer spacing), and $A_{\rm at}$ is the area per carbon atom.
Because $w$ is of a few picometers, we expand the interaction to second order around the flat sheet,
\begin{equation}
V(\mathbf{r}, h - w) \approx V(\mathbf{r}, h) - \left[ V_0'(h) + V_1'(h)\, C(\mathbf{r}) \right] w + \tfrac{1}{2}\, V_0''(h)\, w^{2},
\label{eq:S16expansion}
\end{equation}
where primes denote derivatives with respect to $z$ at $z = h$, $C(\mathbf{r}) \equiv \sum_m \cos(\mathbf{q}_m \cdot \mathbf{r})$ is the moir\'e pattern, and the term $\tfrac{1}{2}V_1''C\,w^{2}$, of higher order in the corrugation, has been dropped. Averaged over a moir\'e cell, $\langle C \rangle = 0$ and $\langle C^{2} \rangle = 3/2$, since each cosine contributes 1/2 and cross terms average to zero.
The uniform term $-V_0'\,w$ only shifts the mean height of the sheet; this shift is absorbed into the equilibrium separation $h$, at which the repulsion of the top sheet is balanced by the attraction of the layers beneath, so that $\langle w \rangle = 0$ in what follows. The curvature term $\tfrac{1}{2}V_0''w^{2}$ acts as an additional elastic foundation; with the C--Pb parameters of \hyperref[sec:model]{\edR{Section~S8}}, $k_0 \equiv V_0''(h) A_{\rm at} \approx 2$--3~N/m per carbon atom, positive, so it stiffens the response.

\textit{Corrugation.}
Minimizing Eq.~\eqref{eq:S16functional} with respect to $w$ gives the Kirchhoff--Love plate equation \cite{Timoshenko1959,Landau1986} on an elastic foundation, loaded by the moir\'e-modulated part of the normal force exerted by the island,
\begin{equation}
\kappa \nabla^{4} w + \frac{k_s}{A_{\rm at}}\, w = V_1'(h)\, C(\mathbf{r}), \qquad k_s \equiv k_f + k_0.
\label{eq:S16plate}
\end{equation}
Here $k_s$ is the stiffness, per carbon atom, of the elastic support of the sheet: the coupling to the layers beneath, $k_f$, plus the curvature of the adhesion to the island, $k_0$.
Since each cosine satisfies $\nabla^{4}\cos(\mathbf{q}_m\cdot\mathbf{r}) = q^{4}\cos(\mathbf{q}_m\cdot\mathbf{r})$, the periodic solution is
\begin{equation}
w(\mathbf{r}) = w_q\, C(\mathbf{r}), \qquad w_q = \frac{V_1'(h)}{\kappa q^{4} + k_s/A_{\rm at}}.
\label{eq:S16w}
\end{equation}
The sheet corrugates in phase with the moir\'e, rising toward the island where the interaction gains more energy by reducing the separation, with an amplitude set by the competition between the modulation of the normal force and the bending stiffness of graphene. For a corrugation energy modulation $A_{\rm at}V_1$ of a few meV per carbon atom, Eq.~\eqref{eq:S16w} gives displacements from a fraction of a picometer to a few picometers, the scale observed in our atomistic simulations (\edR{Fig.~3c,d of the main text}). The simulations give $w_q \approx 0.9$~pm at $0^{\circ}$ and at most $\sim$0.1~pm at $30^{\circ}$. For the Lennard--Jones interaction of \hyperref[sec:model]{\edR{Section~S8}}, the moir\'e harmonic is $V_1(z) = n_{\rm C}\, n_{\rm Pb}\, \tilde{\phi}(G_{\rm Pb}, z)$, where $n_{\rm C}$ and $n_{\rm Pb}$ are the areal densities of carbon atoms and of Pb atoms in the contact layer and $\tilde{\phi}(G, z)$ is the two-dimensional Fourier transform of the C--Pb pair potential at height $z$, evaluated at the first reciprocal vector of the Pb layer, $G_{\rm Pb} = 2.10$~\AA$^{-1}$; deeper Pb layers contribute about 1\%. At the mean separation of the simulations, $h = 3.48$--3.56~\AA, this gives $A_{\rm at} V_1' \approx 6$--9~meV/\AA, and Eq.~\eqref{eq:S16w} gives $w_q \approx 0.3$--0.5~pm and a well of 0.5--1.1~meV\,nm$^{-2}$: the simulated order of magnitude, but smaller. Because $V_1'$ falls steeply with the separation, the well changes by a factor of about 2.5 per 0.1~\AA, and the simulated corrugation is reached for $h \approx 3.3$~\AA; the absolute values of the model are therefore only indicative. A test that does not depend on $V_1'$ or on $h$ follows from eliminating $V_1'$ between Eqs.~\eqref{eq:S16w} and \eqref{eq:S16energy}, $\varepsilon = -\tfrac{3}{4}\left(\kappa q^{4} + k_s/A_{\rm at}\right) w_q^{2}$: the simulated corrugation, $w_q \approx 0.9$~pm, gives a well of 4.0--4.6~meV\,nm$^{-2}$, against 3.7~meV\,nm$^{-2}$ for System~1 (total energy corrected as in \hyperref[sec:protocols]{\edR{Section~S9}}). 
\endgroup

\begingroup
\textit{Flexural energy per unit area.}
Inserting $w = w_q C$ into Eqs.~\eqref{eq:S16functional} and \eqref{eq:S16expansion} and averaging over the moir\'e cell gives the energy per unit area relative to the flat sheet,
\begin{equation}
\frac{E(w_q)}{A} = \frac{3}{4} \left( \kappa q^{4} + k_s/A_{\rm at} \right) w_q^{2} - \frac{3}{2}\, V_1'(h)\, w_q.
\label{eq:S16Ewq}
\end{equation}
The first term is the elastic energy stored in the sheet, $E_{\rm el}$, and the second the change in interfacial energy, $\Delta E_{\rm int}$. Its minimum is at the amplitude of Eq.~\eqref{eq:S16w}, where
\begin{equation}
\frac{E_{\rm el}}{A} = \frac{3}{4}\, \frac{V_1'(h)^{2}}{\kappa q^{4} + k_s/A_{\rm at}}, \qquad
\frac{\Delta E_{\rm int}}{A} = -\frac{3}{2}\, \frac{V_1'(h)^{2}}{\kappa q^{4} + k_s/A_{\rm at}}.
\label{eq:S16parts}
\end{equation}
Hence $\Delta E_{\rm int} = -2E_{\rm el}$: the interfacial gain is twice the elastic cost, as found in the simulations (\edR{Fig.~3b of the main text} and \hyperref[sec:extended]{\edR{Section~S10}}). The net energy per unit contact area is
\begin{equation}
\varepsilon(\theta) \equiv \frac{E_{\rm flex}}{A} = -\frac{3}{4}\, \frac{V_1'(h)^{2}}{\kappa q(\theta)^{4} + k_s/A_{\rm at}}.
\label{eq:S16energy}
\end{equation}
At $0^{\circ}$, $\kappa q^{4} A_{\rm at} \approx$ 31~N/m, whereas the foundation stiffness $k_s \approx 5$~N/m ($k_f$ plus $k_0$), which lowers the well by about 14\% at $0^{\circ}$ and by about 1.5\% at $30^{\circ}$, where $\kappa q^{4}$ is eleven times larger. Neglecting $k_s$ gives the dominant term, $\varepsilon \simeq -\tfrac{3}{4} V_1'(h)^{2}/(\kappa q^{4})$, which is Eq.~1 of the main text.
The uniform adhesion enters only through the equilibrium separation and through its curvature $V_0''$; the uniform pressure $V_0'$ does no work on a corrugation of zero mean, and contributes only through the incomplete moir\'e cells at the boundary of the contact.
Equation~\eqref{eq:S16energy} is a flexural analogue of the Novaco--McTague mechanism, with the sheet relaxing out of plane against $\kappa q^{4} + k_s/A_{\rm at}$ instead of the adsorbate relaxing in plane. Because $q$ grows by a factor of 1.82 between $0^{\circ}$ and $30^{\circ}$, the energy gain falls by about an order of magnitude (a factor of about 9.5 with $k_s$, 11 without), and its angular shape follows from $q(\theta)$ and $k_s$ (compared with the simulations in \hyperref[sec:extended]{\edR{Section~S10}}). Being an energy density, it gives an aligning energy $E(\theta) = A\,\varepsilon(\theta)$, up to a boundary correction, and a restoring torque $T = -A\,d\varepsilon/d\theta$, both proportional to the contact area.
\endgroup

\textit{Local torque distribution.} The energy of Eq.~\eqref{eq:S16energy} fixes the net aligning torque, $T = -A\,d\varepsilon/d\theta$. An energy proportional to the contact area and a torque acting at the contact rim describe the same mechanism. For the periodic corrugation of an infinite contact the local torques cancel over each moir\'e cell, so the net torque can be viewed as transmitted through the strip along the contour where the cells are incomplete. A tangential force $t = \frac{1}{2}|d\varepsilon/d\theta|$ per unit length of contour gives exactly $T = -A\,d\varepsilon/d\theta$ for any contact shape, because $\oint(\mathbf{r}\times d\mathbf{l})_z = 2A$. The rim length and the lever arm each grow as $A^{1/2}$, which is why a torque carried by the boundary is proportional to the area, much as the energy of a gas is extensive while its pressure acts on the walls. The same scaling has been reported for the peak torque of twisted van der Waals contacts \cite{Vijayan2026,Shao2026}. Without flexure, the interfacial energy of the rigid, incommensurate contact depends only weakly on orientation: with the out-of-plane motion of the carbon atoms suppressed, the angular profile is flat to within $\sim$0.1~eV (\edR{Figure~3e of the main text}). The distribution of the torque within the contact, resolved in the atomistic maps of \edR{Figure~4c,d of the main text} and \edR{Figs.~\ref{fig:force_per_atom} and \ref{fig:torque_per_atom}}, follows from symmetry. Across the interior of the contact, the interface is locally indistinguishable from an infinite incommensurate one, and the local contributions to the torque largely compensate each other, by the same symmetry that underlies structural superlubricity \cite{Muser2004}. At the high-symmetry orientations, $\theta = 0^{\circ}$ and $30^{\circ}$, the distribution is balanced and the net torque vanishes; at intermediate angles it acquires a chiral asymmetry that drives the island toward zero twist. The torque per atom is largest at the contact boundary, and above all at the vertices, where this compensation is incomplete. The per-atom values are large and mostly compensating, so the net torque is a small residual of them (\hyperref[sec:torque]{\edR{Section~S14}}); the maps alone do not locate it, although, as argued above, it can be viewed as carried by the boundary.

\begingroup
\textit{Control simulations.}
The harmonic restraint $k$ applied to every carbon atom in the control simulations enters Eq.~\eqref{eq:S16functional} as one more elastic foundation, $k_s \to k_s + k$, and thus suppresses the moir\'e corrugation and the aligning energy together. For $k = 100$~N/m, well above $\kappa q^{4} A_{\rm at} \approx$ 31~N/m, the angular profile is flat (\edR{Fig.~3e of the main text}). The interfacial energy at $\theta = 0^{\circ}$ shown in \edR{Fig.~3f}, by contrast, is dominated by the long-wavelength deformation of the sheet under the island, which is already suppressed by a small restraint.
\endgroup

\cleardoublepage

\bibliography{Bibliography.bib}
%